\documentclass{IEEEoj_pub}
\pdfpagewidth=\paperwidth
\pdfpageheight=\paperheight
\usepackage{cite}
\usepackage{amsmath,amssymb,amsfonts}
\usepackage{algorithm}
\usepackage{algorithmic}
\usepackage{graphicx,color}
\usepackage{array}
\usepackage{textcomp}
\usepackage{xcolor}
\usepackage{tikz}
\usetikzlibrary{arrows.meta,positioning,calc,decorations.pathmorphing}
\usepackage[caption=false,font=footnotesize]{subfig}
\usepackage{float}
\usepackage{placeins}
\usepackage{dblfloatfix}
\usepackage{float}
\usepackage{booktabs}

\makeatletter
\@ifpackageloaded{hyperref}{}{\usepackage[colorlinks=true,linkcolor=red,citecolor=black,urlcolor=black]{hyperref}}
\makeatother
\let\oldref\ref
\renewcommand{\ref}[1]{\textcolor{red}{\oldref{#1}}}
\let\oldeqref\eqref
\renewcommand{\eqref}[1]{\textcolor{red}{\oldeqref{#1}}}

\allowdisplaybreaks[4]
\def\BibTeX{{\rm B\kern-.05em{\sc i\kern-.025em b}\kern-.08em
    T\kern-.1667em\lower.7ex\hbox{E}\kern-.125emX}}
\AtBeginDocument{\definecolor{ojcolor}{cmyk}{0.93,0.59,0.15,0.02}}
\makeatletter
\AtBeginDocument{\@ifpackageloaded{hyperref}{\hypersetup{colorlinks=true,linkcolor=red,citecolor=black,urlcolor=black}}{}}
\makeatother
\def\OJlogo{\vspace{-4pt}\hskip-4pt\includegraphics[height=18pt]{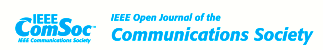}}

\begin{document}

\addtolength{\textheight}{6pt}


\title{Fluid Antenna-Enhanced Maritime \\ D2D Network for Ocean IoT}

\author{Yanfei Su\IEEEauthorrefmark{1}, Yifei Sun\IEEEauthorrefmark{2},
Bojie Lv\IEEEauthorrefmark{3}, Tong Zhang\IEEEauthorrefmark{1},
Wanli Ni\IEEEauthorrefmark{4}, and Shuai Wang\IEEEauthorrefmark{5}}
\affil{School of Information Science and Technology, Harbin Institute of Technology, Shenzhen 518055, China}
\affil{Department of Electrical and Electronic Engineering, Southern University of Science and Technology, Shenzhen 518055, China}
\affil{Advanced Institute for Ocean Research, Southern University of Science and Technology, Shenzhen 518055, China}
\affil{School of Information and
Communication Engineering, Beijing University of Posts and Telecommunications, Beijing 100876, China}
\affil{Shenzhen Institutes of Advanced Technology, Chinese Academy of Sciences, Shenzhen 518055, China}
\corresp{CORRESPONDING AUTHORS: Tong Zhang (e-mail: tongzhang@hit.edu.cn) and Bojie Lv (e-mail: lyubj@mail.sustech.edu.cn).

This work was supported by the National Natural Science Foundation of China (Grant No. 62401229, No. 62371444, and No. 62501351).}
\markboth{IEEE OPEN JOURNAL OF THE COMMUNICATIONS SOCIETY}{SU \textit{et al.}: FLUID ANTENNA-ENHANCED MARITIME D2D NETWORK FOR OCEAN IoT}

\begin{abstract}

Maritime device-to-device (D2D) networks connect buoys and autonomous surface vessels over the sea surface and enable the ocean Internet of Things (IoT). However, a conventional fixed antenna array cannot avoid destructive multipath combining, which weakens desired links while strengthening interference links. Position-reconfigurable fluid antennas (FAs) address this by moving within a prescribed region to enhance desired channels and suppress interference. We formulate the maritime D2D network sum-rate maximization problem with transmit power and transmit- and receive-side FA positions as variables. We then reformulate this problem as a Markov decision process (MDP) and solve it using the twin delayed deep deterministic policy gradient (TD3) algorithm. Simulation results show that the joint design outperforms the deep deterministic policy gradient (DDPG) baseline and the two TD3 ablations, TD3 with fixed power (TD3-FP) and TD3 with fixed antenna positions (TD3-FA). The larger gain over TD3-FA than over TD3-FP indicates that FA position optimization, not power control, dominates the gain. This highlights maritime D2D networks as a promising application for FA enhancement.
\end{abstract}

\begin{IEEEkeywords}
Fluid antenna, device-to-device communication, maritime communications, ocean Internet of Things, deep reinforcement learning, TD3, power control.
\end{IEEEkeywords}

\maketitle

\section{INTRODUCTION}
\label{sec:introduction}

\begin{table*}[!t]

    \centering
    \caption{Summary of main notation.}
    \label{tab:notation}

    \renewcommand{\arraystretch}{0.95}
    \setlength{\tabcolsep}{3pt}
    \footnotesize
    \newcommand{\nsym}[1]{\parbox[t]{0.15\textwidth}{#1}}
    \newcommand{\ndef}[1]{\parbox[t]{0.32\textwidth}{\raggedright #1}}
    \begin{tabular}{@{}llll@{}}
        \toprule
        \nsym{\textbf{Symbol}} & \ndef{\textbf{Definition}} &
        \nsym{\textbf{Symbol}} & \ndef{\textbf{Definition}} \\
        \midrule
        \nsym{$K$, $\mathcal{K}$} & \ndef{Number of D2D pairs and pair index set} &
        \nsym{$\mathrm{Tx}_k$, $\mathrm{Rx}_k$} & \ndef{Transmitter and receiver of D2D pair $k$} \\
        \nsym{$\mathbf{u}_k$, $\mathbf{v}_k$} & \ndef{Transmit/receive FA positions} &
        \nsym{$\mathbf{u}$, $\mathbf{v}$} & \ndef{Stacked FA position vectors} \\
        \nsym{$\mathcal{C}_k^{q}$} & \ndef{FA movement region, $q\in\{\mathrm{t},\mathrm{r}\}$} &
        \nsym{$p_k$, $P_k^{\max}$} & \ndef{Transmit power and its upper limit} \\
        \nsym{$\mathbf{p}$} & \ndef{Power vector} &
        \nsym{$\mathcal{R}_k^{\mathrm{req}}$} & \ndef{Required minimum rate of D2D pair $k$} \\
        \nsym{$L_{k,j}$} & \ndef{Path count on $\mathrm{Tx}_j\!\to\!\mathrm{Rx}_k$} &
        \nsym{$\alpha_{k,j,\ell}$, $\boldsymbol{\Sigma}_{k,j}$} & \ndef{Path gain and path-response matrix} \\
        \nsym{$\lambda$, $\eta$} & \ndef{Wavelength and path loss} &
        \nsym{$\vartheta_{k,j,\ell}$, $\varphi_{k,j,\ell}$} & \ndef{AoA/AoD angle pairs} \\
        \nsym{$\mathbf{e}^{\mathrm r}_{k,j,\ell}$, $\mathbf{e}^{\mathrm t}_{k,j,\ell}$} & \ndef{Receive/transmit projected directions} &
        \nsym{$\rho^{\mathrm r}_{k,j,\ell}$, $\rho^{\mathrm t}_{k,j,\ell}$} & \ndef{Receive/transmit path-length changes} \\
        \nsym{$\mathbf{f}_{k,j}$, $\mathbf{g}_{k,j}$} & \ndef{Receive/transmit field responses} &
        \nsym{$\theta^{\mathrm{gr}}_{k,j}$, $\Gamma_{k,j}^{\mathrm{eff}}$} & \ndef{Grazing angle and effective reflection coefficient} \\
        \nsym{$\Gamma^{\mathrm F}$, $\sigma_{\mathrm h}$} & \ndef{Fresnel coefficient and RMS wave height} &
        \nsym{$\Omega_{k,j}$, $\Omega_{k,j,\ell}$, $\kappa_{k,j,\ell}$} & \ndef{Total/per-path power and diffuse weight} \\
        \nsym{$H^{\mathrm t}$, $H^{\mathrm r}$} & \ndef{Transmit/receive FA heights} &
        \nsym{$d_{k,j}$, $d_0$} & \ndef{Horizontal link distance and reference distance} \\
        \nsym{$h_{k,j}(\mathbf{u}_j,\mathbf{v}_k)$} & \ndef{Channel from $\mathrm{Tx}_j$ to $\mathrm{Rx}_k$} &
        \nsym{$\gamma_k$} & \ndef{SINR of D2D pair $k$} \\
        \nsym{$\mathcal{R}_k$} & \ndef{Achievable rate for D2D pair $k$} &
        \nsym{$\mathcal{R}_{\mathrm{sum}}$} & \ndef{Sum-rate of D2D network} \\
        \nsym{$z_k$, $s_k$} & \ndef{Received signal and symbol} &
        \nsym{$n_k$, $\sigma_k^2$} & \ndef{Noise and its variance} \\
        \nsym{$\mathcal{S}$, $\mathcal{A}$, $\mathcal{P}$} & \ndef{State/action spaces and transition kernel} &
        \nsym{$\mathbf{s}$, $\mathbf{a}$} & \ndef{State and action vectors} \\
        \nsym{$\mathbf{s}_i$, $\mathbf{a}_i$, $r_i$} & \ndef{State, action, and reward at step $i$} &
        \nsym{$\hat{\mathbf{a}}$} & \ndef{Normalized action in $[-1,1]^{5K}$} \\
        \nsym{$\Pi_{\mathcal{A}}(\cdot)$, $\mathbf{J}_{\Pi}$} & \ndef{Feasibility mapping and its Jacobian} &
        \nsym{$\beta$, $[x]^+$} & \ndef{QoS penalty and positive part} \\
        \nsym{$\sum_{t=1}^{T}r_t(\mathbf{a})$} & \ndef{Cumulative penalized reward over an episode} &
        \nsym{$\mu(\mathbf{s}|\omega)$, $\omega$} & \ndef{Actor and its parameters} \\
        \nsym{$Q_m(\mathbf{s},\mathbf{a}|\zeta_m)$, $\zeta_m$} & \ndef{Critic $m$ and its parameters} &
        \nsym{$\mathcal{D}$, $B$} & \ndef{Replay buffer and batch size} \\
        \nsym{$\boldsymbol{\epsilon}^{\mathrm{ex}}$, $\sigma_{\mathrm{ex}}$} & \ndef{Exploration noise and deviation} &
        \nsym{$\boldsymbol{\epsilon}^{\mathrm{tar}}$, $\sigma_{\mathrm{tar}}$, $c_{\mathrm{clip}}$} & \ndef{Target noise, standard deviation and clip bound} \\
        \nsym{$y_i$, $\delta$} & \ndef{TD target and discount factor} &
        \nsym{$\tau$} & \ndef{Soft-update factor} \\
        \nsym{$N_{\mathrm{start}}$, $f_{\mathrm{u}}$} & \ndef{Replay warm-up and update interval} &
        \nsym{$N_{\mathrm{g}}$} & \ndef{Gradient updates per interval} \\
        \nsym{$N_{\mathrm{actor}}$} & \ndef{Actor learning start step} &
        \nsym{$N_{\mathrm{lr}}$} & \ndef{Learning rate warm-up steps} \\
        \nsym{$N_{\mathrm{s}}$, $M$} & \ndef{State dimension and buffer capacity} &
        \nsym{$G$} & \ndef{Discretization levels} \\
        \nsym{$E$, $T$} & \ndef{Training episodes and steps per episode} &
        \nsym{$T_{\mathrm{tot}}$} & \ndef{Total training environment steps} \\
        \nsym{$i$, $b$, $t$, $l$} & \ndef{Step, batch, episode step, and look-ahead indices} &
        \nsym{$H_\text{hidden}$} & \ndef{Neurons in each hidden layer} \\
        \nsym{$\mathcal{L}(\zeta_m)$, $\mathcal{J}(\omega)$} & \ndef{Critic loss and actor objective} &
        \nsym{$\mathbf{a}_{\mathrm{best}}$, $\mathcal{R}_{\mathrm{best}}$} & \ndef{Best action and its rate} \\
        \nsym{$(\cdot)^T$, $|\cdot|$, $\mathbb{E}\{\cdot\}$} & \ndef{Transpose, modulus, and expectation} &
        \nsym{$\mathcal{CN}(\cdot)$, $\mathcal{N}(\cdot)$} & \ndef{Complex and real Gaussian distributions} \\
        \bottomrule
    \end{tabular}

\end{table*}

\IEEEPARstart{M}{aritime} communication connects dense clusters of ships, buoys, and autonomous surface vessels, enabling the maritime Internet of Things (IoT). These nodes exchange data over the sea surface without terrestrial infrastructure \cite{MaritimeIoT,LEOShip,HybridMaritime}. Their ad hoc nature makes device-to-device (D2D) communication suitable for the ocean IoT, especially where terrestrial infrastructure is unavailable \cite{MaritimeCommSurvey,MaritimeD2DNOMA,MaritimeD2DEmergency,MaritimeGEE,MaritimeEdge,SmartBuoyMEC}.

Maritime D2D networks have recently begun to attract attention\cite{MaritimeD2DNOMA,MaritimeD2DEmergency,MaritimeGEE,MaritimeEdge,SmartBuoyMEC}. Cache-aided maritime D2D communication combined with non-orthogonal multiple access (NOMA) was analyzed in \cite{MaritimeD2DNOMA}. Low-altitude-platform deployment and resource management were jointly optimized for emergency maritime D2D communications in \cite{MaritimeD2DEmergency}. Distributed resource allocation for energy-efficient offshore maritime D2D links was developed in \cite{MaritimeGEE}. Mobile-edge deployment and resource management for maritime wireless networks were studied in \cite{MaritimeEdge}. Deep reinforcement learning (DRL)-based joint resource allocation and service migration for smart-buoy-enabled maritime multi-access edge computing (MEC) was proposed in \cite{SmartBuoyMEC}. More recently, knowledge-guided DRL has been applied to timely state estimation in wireless embodied networks, and transformer-enhanced reinforcement learning has been surveyed for communication networks \cite{KGDRL} and \cite{TransRL}. This maritime D2D design, however, relies on fixed antennas and therefore cannot exploit the spatial variability of the over-sea wireless channel.

Fluid antennas (FAs) can reconfigure the antenna shape, size, position, length, orientation, and other radiation characteristics to exploit spatial channel variations \cite{RaoCPSC,HongSIC,XuFAS}. As a simple implementation, FAs can exploit this variability by moving within a prescribed region to a position favorable to the propagation environment. Unlike a fixed antenna array, an FA achieves this flexibility without multiple simultaneously active radio-frequency chains. It can improve diversity, mitigate fading, strengthen desired links, and reshape interference, making it promising for sixth-generation (6G) networks \cite{Kit4,Kit5,Kit6}.

Early FA studies focused on point-to-point links \mbox{\cite{D1,MIMOFAS,FASJCR,FASRIS,FASBER}}. For a receiver-side FA, \cite{D1} derived diversity-gain approximations and a low-complexity port-selection scheme. For FA-enhanced multiple-input multiple-output (MIMO) links, \cite{MIMOFAS} jointly optimized port selection, transmit/receive beamforming, and power allocation, while \cite{FASJCR} used convex relaxation to reduce port-selection complexity. FAs were also combined with reconfigurable intelligent surfaces (RISs) to reduce outage probability \cite{FASRIS}. In addition, \cite{FASBER} minimized the bit-error rate via mixed-integer linear programming for single-input single-output (SISO) and an alternating Frank-Wolfe method for MIMO. These results show the benefit of spatial channel variation in single-link systems.

Research then extended FAs to multiuser systems \mbox{\cite{OFAMA,SlowFAMA,CapacityFASMAC,FASCI,FASISAC,FASBIA,IndoorFASGRPO,FASLLM,EdgeGS}}. Opportunistic fluid antenna multiple access (FAMA) was analyzed in \cite{OFAMA} and \cite{SlowFAMA} in terms of multiplexing gain and port requirements. Joint covariance and antenna-position optimization was studied for uplink millimeter-wave multiple access, and constructive-interference precoding with transmit-side FAs was considered in \cite{CapacityFASMAC} and \cite{FASCI}. Other extensions include integrated sensing and communication (ISAC) \cite{FASISAC}, blind interference alignment under imperfect channel state information (CSI) \cite{FASBIA}, decentralized reinforcement learning (RL) \cite{OFAMA}, indoor joint positioning, beamforming, and power allocation with group relative policy optimization (GRPO) \cite{IndoorFASGRPO}, large language model (LLM)-assisted FA design \cite{FASLLM}, and multiuser edge Gaussian splatting \cite{EdgeGS}. These studies show that FAs substantially improve the performance of multiuser systems relative to conventional fixed-antenna systems.

More recent work has considered interference-limited FA networks, where moving one antenna affects several desired and cross-link channels \mbox{\cite{FASND,MAPPO,MAGRPO,MA}}. Simultaneous nonunique decoding was combined with opportunistic FAMA in \cite{FASND}. Multi-agent proximal policy optimization (PPO) was used for power allocation, and multi-agent GRPO for joint FA positioning, beamforming, and power allocation \cite{MAPPO} and \cite{MAGRPO}. A multi-agent twin delayed deep deterministic policy gradient (TD3) framework with team minimum-mean-square-error (TMMSE) processing was developed in~\cite{MA}. These studies show that FA positioning is particularly effective in interference-limited networks, where reshaping the desired and cross-link channels can strengthen the former, suppress the latter, and improve the achievable rate relative to a fixed-antenna design.

Nevertheless, the existing maritime D2D design relies on fixed antennas \mbox{\cite{MaritimeCommSurvey,MaritimeD2DNOMA,MaritimeD2DEmergency,MaritimeGEE,MaritimeEdge,SmartBuoyMEC}}. Moreover, it remains unclear how much gain FA use provides and whether spatial reconfiguration or power control contributes more to this gain. This raises the central question: \textit{in a maritime D2D network, how large is the gain from FA use, and which contributes more to it, FA position optimization or power control?}

To answer this question, we first formulate a mathmatical optimizaiton problem, then reformulate it as a  Markov decision process (MDP). We solve it using TD3, and compare the resulting design with TD3 with fixed power (TD3-FP) and TD3 with fixed antenna positions (TD3-FA). The main contributions are as follows:
\begin{itemize}

    \item \textit{FA-Enhanced Maritime D2D Problem Formulation}: To our knowledge, this is the first work to introduce FAs into maritime D2D networks, where buoys and vessels share spectrum over the sea surface. We model the over-sea wireless channel as a coherent sum of a direct path, a sea-state-dependent specular reflection, and diffuse scattered paths. We then formulate sum-rate maximization under power, FA movement region, and minimum rate constraints.
    \item \textit{MDP Reformulation and TD3 Algorithm}: We reformulate the joint design as an MDP whose action contains all power and FA coordinates, and apply TD3 \cite{td3} directly to this continuous-action MDP. A feasibility mapping enforces power and FA movement region constraints. Clipped double-$Q$ targets, delayed actor updates, and target-policy smoothing reduce overestimation, critic sensitivity, and narrow-peak exploitation.
    \item \textit{Simulation Studies}: We compare the proposed design with DDPG, TD3-FP, and TD3-FA over three sweeps of $K=3$--$6$ D2D pairs, $P_{\max}=0.5$--$2.0$~W, and FA movement region sizes of $1.5$--$3$ wavelengths. At every tested point, the proposed design attains the highest sum-rate in both training and noise-free evaluation, with relative gains of up to about 13\%, 60\%, and 348\% over DDPG, TD3-FP, and TD3-FA, respectively. This shows optimizing FA positions is more important than optimizing transmit power.
\end{itemize}

Table~\ref{tab:notation} summarizes the notation used in this paper. The remainder of this paper is organized as follows. Sections~II and III present the system model and the joint optimization problem, respectively. Section~IV formulates the MDP, and Section~V develops the TD3-based solution. Section~VI presents the simulation results, and Section~VII concludes the paper.

\section{SYSTEM MODEL}
\label{sec:system}

In this section, we first introduce the maritime channel model and then define the signal-to-interference-plus-noise ratio (SINR) and the sum-rate metrics.

\subsection{MARITIME CHANNEL MODEL}
\label{sec:channel}

\begin{figure}[!t]

    \centering
    \includegraphics[width=0.95\columnwidth]{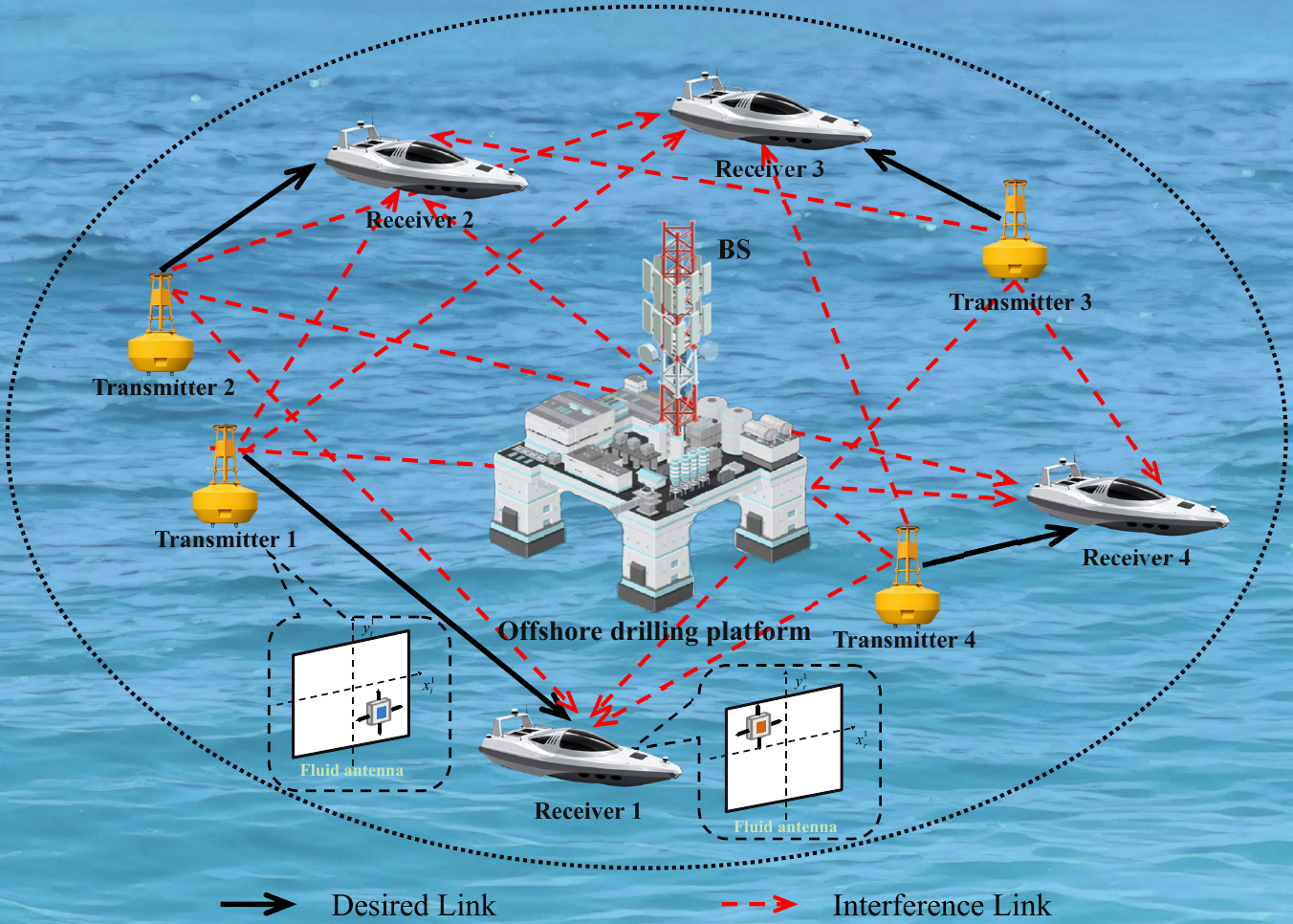}
    \caption{The considered FA-enhanced maritime D2D network in an ocean environment.}
    \label{fig:system_model}
\end{figure}

As shown in Fig.~\ref{fig:system_model}, we consider $K$ maritime D2D pairs that operate over the ocean surface and share the same time-frequency resource. Each pair consists of two maritime nodes, such as buoys or autonomous surface vessels. Let $\mathcal{K}:=\{1,\ldots,K\}$ denote the pair index set, and let transmitter $\mathrm{Tx}_k$ communicate with its intended receiver $\mathrm{Rx}_k$. An offshore platform acts as a central controller. It obtains the CSI required for the optimization, computes the transmit power and FA positions, and sends the resulting control commands to the D2D nodes. Each transmitter and receiver is equipped with one FA mounted at a fixed height. The position of the FA at $\mathrm{Tx}_k$ is denoted by
\begin{equation}
    \mathbf{u}_k=[x_{k}^{\mathrm{t}},y_{k}^{\mathrm{t}}]^T\in\mathcal{C}_{k}^{\mathrm{t}},
\end{equation}
and the position of the FA at $\mathrm{Rx}_k$ is
\begin{equation}
    \mathbf{v}_k=[x_{k}^{\mathrm{r}},y_{k}^{\mathrm{r}}]^T\in\mathcal{C}_{k}^{\mathrm{r}},
\end{equation}
where $(x_k^{\mathrm t},y_k^{\mathrm t})$ and $(x_k^{\mathrm r},y_k^{\mathrm r})$ are the local coordinates in the transmit- and receive-side FA movement planes, respectively, and $\mathcal{C}_{k}^{\mathrm{t}}\subset\mathbb{R}^2$ and $\mathcal{C}_{k}^{\mathrm{r}}\subset\mathbb{R}^2$ are compact FA movement regions determined by the corresponding FA hardware. We define the stacked position vectors as $\mathbf{u}:=[\mathbf{u}_1^T,\ldots,\mathbf{u}_K^T]^T$ and $\mathbf{v}:=[\mathbf{v}_1^T,\ldots,\mathbf{v}_K^T]^T$.

The channel from $\mathrm{Tx}_j$ to $\mathrm{Rx}_k$ depends on the FA positions at both ends. Following the geometric field-response model in \cite{MAField} and the over-sea multipath description in \cite{SeaMultipath}, we decompose this channel into the receive-side field response, the path response, and the transmit-side field response as
\begin{align}
    h_{k,j}(\mathbf{u}_j,\mathbf{v}_k)
     &=\mathbf f_{k,j}^{H}(\mathbf v_k)
      \boldsymbol{\Sigma}_{k,j}\mathbf g_{k,j}(\mathbf u_j) \notag\\
      &=\sum_{\ell=1}^{L_{k,j}}\alpha_{k,j,\ell}
      e^{-i\frac{2\pi}{\lambda}
      \left(\rho^{\mathrm r}_{k,j,\ell}(\mathbf v_k)
      -\rho^{\mathrm t}_{k,j,\ell}(\mathbf u_j)\right)},
    \label{eq:field_response}
\end{align}
where $(\cdot)^H$ denotes the conjugate transpose, $L_{k,j}$ is the number of resolvable propagation paths, and $\lambda$ is the carrier wavelength. Positions are measured relative to a reference point in each FA movement region. For path $\ell$, let $\vartheta_{k,j,\ell}=(\xi^{\mathrm r}_{k,j,\ell}, \psi^{\mathrm r}_{k,j,\ell})$ and $\varphi_{k,j,\ell}=(\xi^{\mathrm t}_{k,j,\ell}, \psi^{\mathrm t}_{k,j,\ell})$ denote its angle-of-arrival (AoA) and angle-of-departure (AoD) pairs, respectively, where $\xi^{q}_{k,j,\ell}$ and $\psi^{q}_{k,j,\ell}$ denote the elevation and azimuth angles, respectively, for $q\in\{\mathrm r,\mathrm t\}$. Their projections onto the two-dimensional receive and transmit FA planes are given by
{\setlength{\abovedisplayskip}{0pt}
 \setlength{\belowdisplayskip}{0pt}
 \setlength{\abovedisplayshortskip}{0pt}
 \setlength{\belowdisplayshortskip}{0pt}%
\begin{subequations}\label{eq:projected_directions}
    \begin{align}
    \mathbf e^{\mathrm r}_{k,j,\ell}
    &=\begin{bmatrix}
    \cos\xi^{\mathrm r}_{k,j,\ell}\cos\psi^{\mathrm r}_{k,j,\ell} &
    \cos\xi^{\mathrm r}_{k,j,\ell}\sin\psi^{\mathrm r}_{k,j,\ell}
    \end{bmatrix}^{T},\label{eq:receive_projected_direction}\\
    \mathbf e^{\mathrm t}_{k,j,\ell}
    &=\begin{bmatrix}
    \cos\xi^{\mathrm t}_{k,j,\ell}\cos\psi^{\mathrm t}_{k,j,\ell} &
    \cos\xi^{\mathrm t}_{k,j,\ell}\sin\psi^{\mathrm t}_{k,j,\ell}
    \end{bmatrix}^{T}.\label{eq:transmit_projected_direction}
    \end{align}
\end{subequations}}

Accordingly, moving either FA changes the length of path $\ell$, relative to the corresponding reference point, by
\begin{subequations}\label{eq:path_length_variations}
\begin{align}
    \rho^{\mathrm r}_{k,j,\ell}(\mathbf v_k)
    &=\left(\mathbf e^{\mathrm r}_{k,j,\ell}\right)^{T}\mathbf v_k,\label{eq:rho_r}\\*
    \rho^{\mathrm t}_{k,j,\ell}(\mathbf u_j)
    &=\left(\mathbf e^{\mathrm t}_{k,j,\ell}\right)^{T}\mathbf u_j.\label{eq:rho_t}
\end{align}
\end{subequations}
The two field-response vectors in \eqref{eq:field_response} collect the resulting phase shifts across all paths \cite{MAField} and \cite{MAMIMO}:
\begin{subequations}\label{eq:field_response_vectors}
    \begin{align}
    \mathbf f_{k,j}(\mathbf v_k)
    &=\left[e^{i\frac{2\pi}{\lambda}
       \rho^{\mathrm r}_{k,j,1}(\mathbf v_k)},\ldots,
       e^{i\frac{2\pi}{\lambda}
       \rho^{\mathrm r}_{k,j,L_{k,j}}(\mathbf v_k)}\right]^T,
       \label{eq:receive_field_response}\\
    \mathbf g_{k,j}(\mathbf u_j)
    &=\left[e^{i\frac{2\pi}{\lambda}
       \rho^{\mathrm t}_{k,j,1}(\mathbf u_j)},\ldots,
       e^{i\frac{2\pi}{\lambda}
       \rho^{\mathrm t}_{k,j,L_{k,j}}(\mathbf u_j)}\right]^T.
       \label{eq:transmit_field_response}
    \end{align}
\end{subequations}
The diagonal path-response matrix is denoted by $\boldsymbol{\Sigma}_{k,j}:=\operatorname{diag} \{\alpha_{k,j,\ell}\}_{\ell=1}^{L_{k,j}}$, where $\alpha_{k,j,\ell}$ is the complex gain of path $\ell$ at the reference positions.

Thus, $h_{k,k}$ is the desired channel of D2D pair $k$, whereas $h_{k,j}$ ($j\ne k$) is the cross-link channel from $\mathrm{Tx}_j$ to $\mathrm{Rx}_k$. Eq.~\eqref{eq:field_response} exposes the network coupling. Moving $\mathrm{Tx}_j$ or $\mathrm{Rx}_k$ changes every channel originating from or incident on that node, so the resulting phase rotations reshape both the desired-signal and interference power.

Eq.~\eqref{eq:field_response} models the sea surface directly. Path $\ell=1$ can be interpreted as the direct path, path $\ell=2$ as the specular reflection, and the remaining paths as diffuse components, with $L_{k,j}$ increasing with the sea state. The specular component is attenuated by reflection at the sea surface. For a locally smooth surface, the Fresnel coefficient $\Gamma^{\mathrm F}$ depends on the grazing angle $\theta^{\mathrm{gr}}_{k,j}$ and the complex permittivity of seawater \cite{ITURP527}. Surface roughness further reduces the coherence of the reflected field through a roughness factor \cite{SeaRoughness}, yielding the effective reflection coefficient

\begin{equation}
    \Gamma_{k,j}^{\mathrm{eff}}
    =\Gamma^{\mathrm F}(\theta^{\mathrm{gr}}_{k,j})
    \exp(-2(2\pi\sigma_{\mathrm h}    \sin\theta^{\mathrm{gr}}_{k,j}/\lambda)^{2}),
    \label{eq:sea_reflection}
\end{equation}

\noindent where $\sigma_{\mathrm h}$ is the root-mean-square (RMS) wave height, which grows with wind speed and sea state, and the grazing angle follows from the two-ray deployment \cite{SeaMultipath} and \cite{SeaRoughness} as

\begin{equation}
    \theta^{\mathrm{gr}}_{k,j}=\arctan\!\left(
    \frac{H^{\mathrm t}+H^{\mathrm r}}{d_{k,j}}\right),
    \label{eq:grazing_angle}
\end{equation}

\noindent with $H^{\mathrm t}$ and $H^{\mathrm r}$ denoting the transmit and receive FA heights above the mean sea surface. Here, $d_{k,j}$ is the horizontal distance between the transmit- and receive-side reference points of the $\mathrm{Tx}_j\to\mathrm{Rx}_k$ link. The effective reflection coefficient in \eqref{eq:sea_reflection} is incorporated into the channel through the per-path gains in \eqref{eq:field_response}, which is written as

\begin{equation}
    \alpha_{k,j,\ell}
    =\sqrt{\Omega_{k,j,\ell}}\,
    e^{i\phi^{\mathrm{ref}}_{k,j,\ell}}
    \times
    \begin{cases}
    1, & \ell=1,\\
    \Gamma_{k,j}^{\mathrm{eff}}, & \ell=2,\\
    \kappa_{k,j,\ell}, & \ell\geq3,
    \end{cases}
    \label{eq:path_gain_decomposition}
\end{equation}

\noindent where $\Omega_{k,j,\ell}$ is the nonnegative nominal power weight of path $\ell$ before the reflection or diffuse multiplier, $\kappa_{k,j,\ell}\sim\mathcal{CN}(0,1)$ is the random diffuse weight, and $\phi^{\mathrm{ref}}_{k,j,\ell}$ is the reference phase. Hence, the direct and specular paths enter the coherent sum with the deterministic weights $1$ and $\Gamma_{k,j}^{\mathrm{eff}}$, whereas the diffuse paths carry zero-mean complex Gaussian weights that represent diffuse sea-surface scattering, as modeled in \cite{SeaMultipath} and \cite{SeaHe2022}.

\subsection{SINR AND SUM-RATE METRICS}

Let $p_k\in[0,P_k^{\max}]$ and $s_k$ denote the transmit power and unit-power information symbol of D2D pair $k$, respectively, where $\mathbb{E}\{|s_k|^2\}=1$. The signal received at $\mathrm{Rx}_k$ is
\begin{equation}
    z_k=
    \sqrt{p_k}h_{k,k}(\mathbf{u}_k,\mathbf{v}_k)s_k+
    \sum_{j\neq k}\sqrt{p_j}h_{k,j}(\mathbf{u}_j,\mathbf{v}_k)s_j+n_k,
\end{equation}
where $n_k\sim\mathcal{CN}(0,\sigma_k^2)$ is additive white Gaussian noise.

When each receiver treats cross-link interference as noise, the SINR of D2D pair $k$ is
\begin{equation}
    \gamma_k(\mathbf{p},\mathbf{u},\mathbf{v})=
    \frac{p_k|h_{k,k}(\mathbf{u}_k,\mathbf{v}_k)|^2}
    {\sum_{j\neq k}p_j|h_{k,j}(\mathbf{u}_j,\mathbf{v}_k)|^2+\sigma_k^2},
    \label{eq:sinr}
\end{equation}
where $\mathbf{p}:=[p_1,\ldots,p_K]^T$. Assuming Gaussian signaling and unit bandwidth, the achievable spectral efficiency under interference-as-noise decoding \cite{DRLCSI} is
\begin{equation}
    \mathcal{R}_k(\mathbf{p},\mathbf{u},\mathbf{v})=\log_2\left(1+\gamma_k(\mathbf{p},\mathbf{u},\mathbf{v})\right).
\end{equation}

We use equal pair priorities, i.e., the unit-weight special case of weighted sum-rate maximization. The corresponding network utility is the sum-rate, given by
\begin{equation}
    \mathcal{R}_{\mathrm{sum}}(\mathbf{p},\mathbf{u},\mathbf{v})=
    \sum_{k=1}^{K}\mathcal{R}_k(\mathbf{p},\mathbf{u},\mathbf{v}).
\end{equation}

\section{PROBLEM FORMULATION}
\label{sec:problem}

We jointly optimize the transmit power and the transmit- and receive-side FA positions. The sum-rate maximization problem is formulated as follows:
\begin{subequations}
    \begin{align}
     \text{P1}:\,\,\,   \max_{\mathbf{p},\mathbf{u},\mathbf{v}}\quad
        & \mathcal{R}_{\mathrm{sum}}(\mathbf{p},\mathbf{u},\mathbf{v})
        \label{eq:problem_obj}\\
        \mathrm{s.t.}\quad
        & 0\leq p_k\leq P_k^{\max},\quad \forall k\in\mathcal{K}, \label{14b} \\
        & \mathbf{u}_k\in\mathcal{C}_{k}^{\mathrm{t}},\quad \forall k\in\mathcal{K}, \label{14c}\\
        & \mathbf{v}_k\in\mathcal{C}_{k}^{\mathrm{r}},\quad \forall k\in\mathcal{K}, \label{14d}\\
        & \mathcal{R}_k(\mathbf{p},\mathbf{u},\mathbf{v}) \ge \mathcal{R}_k^{\mathrm{req}}, \quad \forall k\in\mathcal{K}, \label{14e}
    \end{align}
    \label{eq:problem}
\end{subequations}
\noindent{}\!\!\!\!where constraint \eqref{14b} bounds each transmit power by its maximum transmit power, whereas constraints \eqref{14c} and \eqref{14d} restrict the transmit- and receive-side FAs, respectively, to their feasible regions, and constraint \eqref{14e} specifies the minimum rate requirement, i.e., quality-of-service (QoS), for every pair.

Problem P1 is non-convex and strongly coupled. Increasing one transmitter's power strengthens its desired signal but also raises the interference seen by the other receivers. Likewise, moving one FA changes several oscillatory multipath channels through \eqref{eq:field_response}. The minimum rate constraints further couple the decisions across pairs. Finally, the action contains $K$ power and $4K$ coordinates, so discretizing every scalar variable into $G$ levels would require examining $G^{5K}$ combinations.

\section{MDP REFORMULATION}
\label{sec:mdp}

We reformulate Problem P1 as the MDP tuple
$\langle\mathcal{S},\mathcal{A},\mathcal{P},r,\delta\rangle$, where
$\mathcal{S}$ and $\mathcal{A}$ are the state and action spaces,
$\mathcal{P}$ is the transition kernel, $r$ is the immediate reward, and
$\delta\in[0,1)$ is the discount factor.

\subsection{STATE}
\label{sec:state}

The state describes the optimization instance and excludes the decision
variables of the current step. For rectangular FA movement regions, it is written as
\begin{equation}
    \begin{aligned}
        \mathbf{s}=\big[
        &\{\alpha_{k,j,\ell},\vartheta_{k,j,\ell},\varphi_{k,j,\ell}\}_{k,j,\ell},\
        \{\sigma_k^2/P_{\max}\}_{k=1}^{K},\\
        &\{P_k^{\max}\}_{k=1}^{K},\
        \{\mathbf{u}_k,\mathbf{v}_k\}_{k=1}^{K}\big],
    \end{aligned}
    \label{eq:state}
\end{equation}
where we set $P_k^{\max}=P_{\max}$ for all $k$, so $\sigma_k^2/P_{\max}$ is the noise power normalized by the transmit-power limit, and $\mathbf{u}_k$ and $\mathbf{v}_k$ are the current transmit- and receive-side FA coordinates. The state carries the channel of every link through the path gains and the AoA/AoD pairs of \eqref{eq:projected_directions}, together with the per-pair design parameters and the current antenna positions. Because the networks require real-valued inputs, each complex path gain $\alpha_{k,j,\ell}$ enters the state through its real and imaginary parts. The current coordinates are included because the action displaces the antennas. Hence, when every link has $L$ paths, each path contributes two entries for its gain and four for its two angle pairs, whereas each pair contributes one entry for the normalized noise power, one for its maximum transmit power, and four for its coordinates, giving $N_{\mathrm{s}}=6K^2L+6K$.

\subsection{ACTION AND FEASIBILITY MAPPING}
\label{sec:action}

The action collects all optimization variables and lies in the compact set
$\mathcal{A}=\prod_k[0,P_k^{\max}]\times\prod_k\mathcal{C}_k^{\mathrm{t}}
\times\prod_k\mathcal{C}_k^{\mathrm{r}}$:
\begin{equation}
    \mathbf{a}=[\mathbf{p}^{T},\mathbf{u}^{T},\mathbf{v}^{T}]^{T}
    \in\mathcal{A}.
    \label{eq:mdp_action}
\end{equation}
A continuous-control policy first produces a normalized action $\hat{\mathbf{a}}\in[-1,1]^{5K}$, which the feasibility mapping $\Pi_{\mathcal{A}}:[-1,1]^{5K}\rightarrow\mathcal{A}$ converts into power and coordinates. For a rectangular FA movement region, the components are mapped as
\begin{align}
    p_k&=\frac{\hat p_k+1}{2}P_k^{\max},
    \label{eq:power_mapping}\\
    x_k^{\mathrm{t}}&=x_{k,\min}^{\mathrm{t}}
    +\frac{\hat{x}_k^{\mathrm{t}}+1}{2}
    \left(x_{k,\max}^{\mathrm{t}}-x_{k,\min}^{\mathrm{t}}\right),
    \label{eq:coordinate_mapping}
\end{align}
where $x_{k,\min}^{\mathrm t}$ and $x_{k,\max}^{\mathrm t}$ are the lower and upper bounds of the $x$-coordinate in $\mathcal C_k^{\mathrm t}$, respectively, and analogous affine mappings apply to the other coordinates. In compact form:
\begin{equation}
    \mathbf{a}=\Pi_{\mathcal{A}}(\hat{\mathbf{a}}).
    \label{eq:action_projection}
\end{equation}
In \eqref{eq:action_projection}, $\Pi_{\mathcal{A}}(\cdot)$ denotes the component-wise feasibility mapping, which applies the affine rule in \eqref{eq:power_mapping} to each of the $K$ power components and the rule in \eqref{eq:coordinate_mapping} to each of the $4K$ coordinate components, using the lower and upper bounds of the corresponding axis. Consequently, every action evaluated by the environment satisfies the power and
FA movement region constraints.

\subsection{REWARD}
\label{sec:reward}

Without the minimum rate constraints, the reward would reduce to the sum-rate $\mathcal{R}_{\mathrm{sum}}(\mathbf{p}_i,\mathbf{u}_i,\mathbf{v}_i)$. To steer the search away from QoS violations while preserving a graded learning signal, the reward at step $i$ is defined as

\begin{equation}
    r_i=\mathcal{R}_{\mathrm{sum}}(\mathbf{p}_i,\mathbf{u}_i,\mathbf{v}_i)
    -\beta\sum_{k=1}^{K}[\mathcal{R}_k^{\mathrm{req}}-\mathcal{R}_k(\mathbf{p}_i,\mathbf{u}_i,\mathbf{v}_i)]^{+},
    \label{eq:penalized_reward}
\end{equation}

\noindent where $\beta>0$ is the penalty coefficient and $[x]^+=\max\{x,0\}$. The feasibility mapping enforces the power and FA movement region constraints exactly, whereas the finite penalty guides the search without guaranteeing satisfaction of the minimum rate constraints.

\subsection{STATE TRANSITION}

In this setting, the channel and system parameters remain fixed throughout an episode and form the constant part of the state. Once the action is projected onto the feasible power and movement constraints, the environment updates only the transmit- and receive-side FA coordinates in the state. The transition is therefore deterministic, the fixed context is unchanged, and only the normalized FA coordinates are updated according to the action.

\begin{figure*}[!tb]

    \centering
    \includegraphics[width=0.9\textwidth]{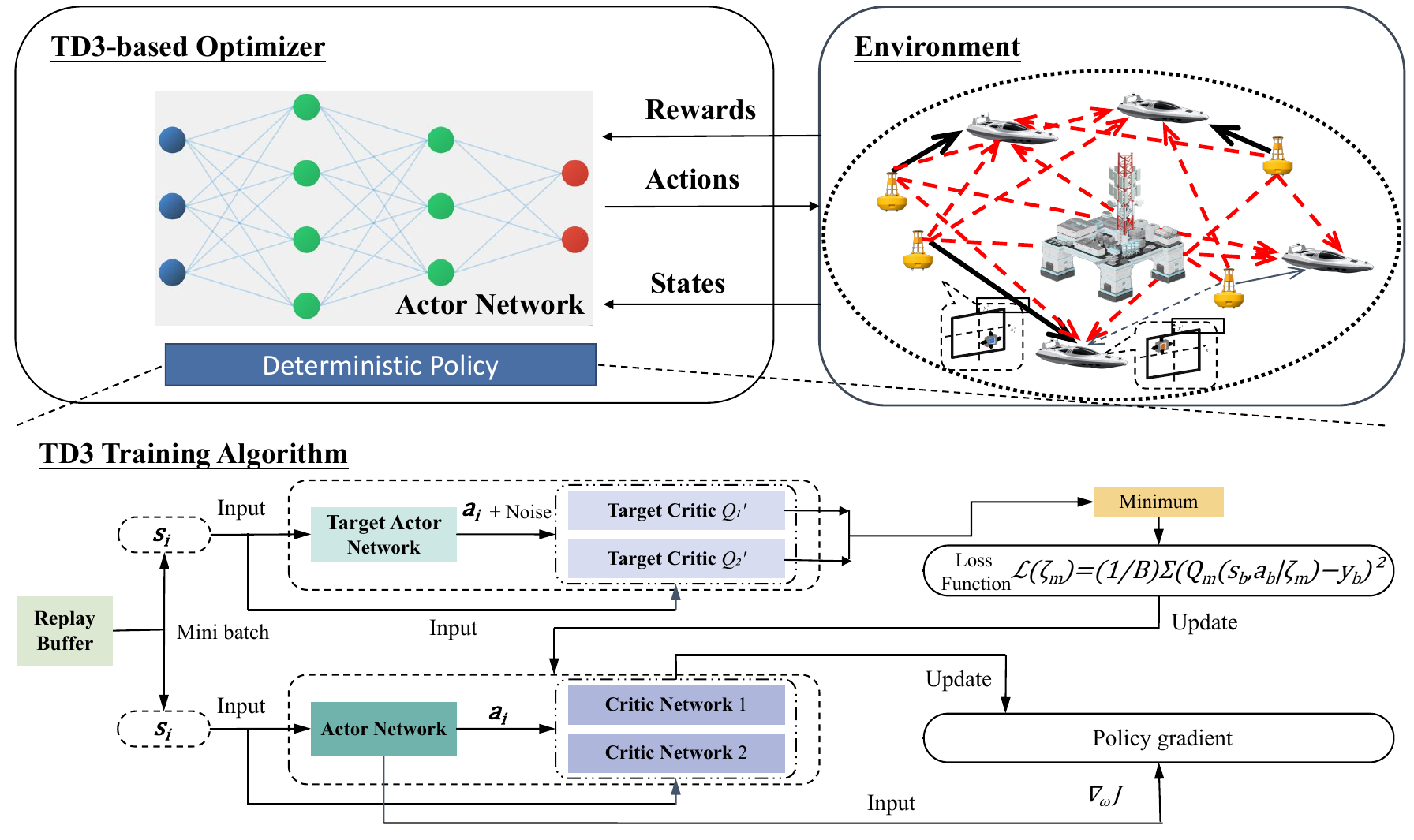}
    \caption{TD3 for the considered maritime D2D network.}
    \label{fig:TD3_algorithm}
\end{figure*}

\section{TD3-BASED OPTIMIZATION}
\label{sec:td3}

 TD3 improves upon DDPG by using twin critics and delayed policy updates to reduce overestimation. The resulting TD3 procedure is shown in Fig.~\ref{fig:TD3_algorithm}.

\subsection{FROM DIRECT ACTION SEARCH TO TD3}
\label{sec:td3_motivation}

For a fixed state $\mathbf{s}$ in \eqref{eq:state}, P1 reduces to a search over the action $\mathbf{a}$ in \eqref{eq:mdp_action}, with the cumulative penalized reward over an episode as the objective
\begin{equation}
    \max_{\mathbf{a}\in\mathcal{A}} \sum_{t=1}^{T}r_t(\mathbf{a}),
    \label{eq:direct_search}
\end{equation}
where $T$ is the number of steps in an episode and $r_t(\mathbf{a})$ is the reward in \eqref{eq:penalized_reward} evaluated at the same candidate action $\mathbf{a}$ at step $t$ of that episode. Here, $t$ is the episode-step index. The penalty renders \eqref{eq:direct_search} a surrogate for P1.

An actor-critic method replaces these unrelated trials with a parameterized search. The actor $\mu(\mathbf{s}|\omega)$ maps the state to a normalized action that $\Pi_{\mathcal{A}}$ converts into an action, while the critic $Q(\mathbf{s},\mathbf{a}|\zeta)$ approximates the value of that action and supplies a differentiable direction for improving the actor. For the continuing MDP used by TD3, the critic represents the discounted return
\begin{equation}
    Q^{\mu}(\mathbf{s}_i,\mathbf{a}_i)
    =\mathbb{E}_{\mu}\!\left[
    \sum_{l=0}^{\infty}\delta^{l}r_{i+l}
    \mid \mathbf{s}_i,\mathbf{a}_i\right],
    \label{eq:return}
\end{equation}
where $l$ is the look-ahead step index, and the expectation is over trajectories that start from $(\mathbf{s}_i,\mathbf{a}_i)$ and subsequently follow policy $\mu$.

DDPG \cite{ddpg} implements this scheme with an online actor-critic pair, target networks, a replay buffer, and exploration noise. Given the target action $\mathbf{a}'=\Pi_{\mathcal{A}}(\mu'(\mathbf{s}'|\omega'))$, its single-critic Bellman target is
\begin{equation}
    y^{\mathrm{DDPG}}=r+\delta Q'(\mathbf{s}',\mathbf{a}'|\zeta').
    \label{eq:ddpg_target}
\end{equation}
Here, $r$ is the immediate reward and $\mathbf{s}'$ is the next state. The target actor $\mu'$ and target critic $Q'$ are parameterized by $\omega'$ and $\zeta'$, respectively. The critic is fitted by minimizing the squared error to $y^{\mathrm{DDPG}}$, while the actor maximizes the critic's estimate, which converts reward evaluations into gradient-guided search and reuses past evaluations through off-policy replay. However, because the same critic both evaluates and guides the actor, approximation errors can make some actions appear better than they are, and the actor then moves toward these erroneously high values. This overestimation is especially harmful here, because a small FA displacement changes the phases of several desired and interfering paths simultaneously and makes the reward surface sharp and difficult to approximate.

TD3 \cite{td3} retains the DDPG framework and adds three complementary safeguards that mitigate this overestimation.
\begin{itemize}
    \item \emph{Clipped double $Q$-learning}: two independently initialized critics estimate the same state-action value, and the smaller target estimate is used, so that an accidentally optimistic estimate at one candidate FA position cannot directly become the training target.
    \item \emph{Delayed policy updates}: the critics are updated at each scheduled gradient-update round, whereas, once actor learning starts, the actor and target networks are updated once every two critic updates, so that the actor follows a value surface that has undergone more fitting steps instead of chasing short-lived critic fluctuations.
    \item \emph{Target-policy smoothing}: clipped noise is added to the target action before the target critics are queried, so that the target reflects a small neighborhood of feasible actions rather than the value of one possibly spurious sharp peak of the learned critic.
\end{itemize}

Together, these mechanisms make the optimizer more conservative and stable for the coupled action in \eqref{eq:mdp_action}. Clipped double-$Q$ targets curb optimistic evaluation, delayed updates curb rapid policy chasing, and target-policy smoothing curbs exploitation of isolated critic spikes. None of these mechanisms replaces the explicit feasibility check, because a finite QoS penalty is not a hard constraint.

\subsection{TD3 TRAINING PROCEDURE}
\label{sec:training}

TD3 training alternates between environment interaction and off-policy gradient updates. At each iteration, the actor maps the current state to a normalized action, exploration noise is added and clipped, and the feasibility mapping produces a feasible action as in \eqref{eq:td3_action}. The environment returns the reward in \eqref{eq:penalized_reward}, and the resulting transition is stored in the replay buffer. After the replay warm-up, scheduled updates sample mini-batches, form the smoothed clipped double-$Q$ target in \eqref{eq:td3_target}, and fit the two critics by \eqref{eq:critic_loss}. Every two critic updates, the actor is improved by \eqref{eq:policy_gradient} and the target networks are soft-updated by \eqref{eq:soft_update}. Scheduled noise-free evaluations retain the best feasible action, which is returned after training. The details are as follows.

The terms ``online'' and ``target'' refer to two copies of each network with distinct roles. The online networks are updated by gradient descent using the most recent mini-batch, whereas the target networks are updated gradually and provide a slowly evolving reference for the Bellman target. The replay buffer stores transitions generated under earlier policy parameters. Sampling random mini-batches from the buffer reduces temporal correlation and allows each stored state-action pair to be reused across many updates. Such reuse improves sample efficiency, although the relative costs of simulation and network computation depend on the implementation and network size.

Initially, each target network is copied from its online counterpart. At iteration $i$, exploration noise is added and clipped in the normalized action space before the feasibility mapping is applied:
\begin{subequations}\label{eq:td3_action}
    \begin{align}
    \hat{\mathbf{a}}_i&=\mathrm{clip}\!\left(
    \mu(\mathbf{s}_i|\omega)+\boldsymbol{\epsilon}_i^{\mathrm{ex}},-1,1
    \right),
    \label{eq:td3_action_clip}\\
    \mathbf{a}_i&=\Pi_{\mathcal{A}}(\hat{\mathbf{a}}_i).
    \label{eq:td3_action_proj}
    \end{align}
\end{subequations}
where $\mu(\mathbf{s}_i|\omega)$ is the actor network with parameters $\omega$ that maps the state to a normalized action, $\boldsymbol{\epsilon}_i^{\mathrm{ex}}\sim\mathcal{N}(\mathbf{0},\sigma_{\mathrm{ex}}^2\mathbf{I})$ is the exploration noise, $\mathbf{I}$ is the identity matrix, and $\mathrm{clip}(\cdot,\cdot,\cdot)$ projects each component onto the specified interval. The transition $(\mathbf{s}_i,\mathbf{a}_i,r_i,\mathbf{s}_{i+1})$ is stored in the replay buffer $\mathcal{D}$. The standard deviation $\sigma_{\mathrm{ex}}$ controls the radius of the exploratory search.

During evaluation, exploration noise is removed entirely. The actor output is projected once, and the resulting action is scored by the environment. During training, by contrast, the noisy action in \eqref{eq:td3_action} is essential. Without it, a deterministic actor would repeatedly observe only its current choice and could therefore fail to discover better power-position combinations.

The training schedules have distinct roles. The replay warm-up $N_{\mathrm{start}}$ denotes the number of collected transitions required before critic gradient updates begin. Actor learning starts once the global environment-step count reaches $N_{\mathrm{actor}}$, after which the TD3 actor is updated every 2 critic-update rounds. The learning rate warm-up $N_{\mathrm{lr}}$ denotes the initial number of environment steps during which learning rate decay is disabled. It is separate from the replay-buffer warm-up. The update interval $f_{\mathrm{u}}$ together with the number of gradient-update rounds $N_{\mathrm{g}}$ specifies that $N_{\mathrm{g}}$ gradient-update rounds are performed every $f_{\mathrm{u}}$ environment steps after replay warm-up.

For each sampled transition, independent target noise is clipped component-wise and added in the same normalized space:
\begin{subequations}\label{eq:target_smoothing}
    \begin{align}
    \tilde{\hat{\mathbf{a}}}_{i+1}
    &=\mathrm{clip}\!\left(
    \mu'(\mathbf{s}_{i+1}|\omega')+
    \mathrm{clip}(\boldsymbol{\epsilon}_i^{\mathrm{tar}},-c_{\mathrm{clip}},c_{\mathrm{clip}}),-1,1
    \right),
    \label{eq:target_smoothing_clip}\\
    \tilde{\mathbf{a}}_{i+1}
    &=\Pi_{\mathcal{A}}(\tilde{\hat{\mathbf{a}}}_{i+1}),
    \label{eq:target_smoothing_proj}
    \end{align}
\end{subequations}
where $\boldsymbol{\epsilon}_i^{\mathrm{tar}}\sim \mathcal{N}(\mathbf{0},\sigma_{\mathrm{tar}}^2\mathbf{I})$, and $c_{\mathrm{clip}}>0$ bounds each component of the target noise. The vectors $\tilde{\hat{\mathbf{a}}}_{i+1}$ and $\tilde{\mathbf{a}}_{i+1}$ are the smoothed target actions in the normalized action space and in $\mathcal{A}$, respectively. Although both noises are zero-mean Gaussian, exploration noise in \eqref{eq:td3_action} diversifies the collected experience, whereas target noise in \eqref{eq:target_smoothing} regularizes the Bellman target. The two noises serve different purposes.

The clipped double-$Q$ target is
\begin{equation}
    y_i=r_i+\delta\min_{m\in\{1,2\}}
    Q_m'(\mathbf{s}_{i+1},\tilde{\mathbf{a}}_{i+1}|\zeta_m').
    \label{eq:td3_target}
\end{equation}

Here, $Q_m'$ and $\zeta_m'$ are the $m$-th target critic and its parameters. Eq.~\eqref{eq:td3_target} is the central TD3 learning signal.
It states that the value of the observed action should match the reward just measured plus the discounted value of the next action recommended by the slow target policy. The two target critics evaluate exactly the same smoothed next action. Taking their minimum implements the clipped double-$Q$ rule.

When optimizing the critics, $y_b$ is treated as a constant, so gradients are not propagated through the target actor or target critics.

Each critic is fitted independently by
\begin{equation}
    \mathcal{L}(\zeta_m)=\frac{1}{B}\sum_{b=1}^{B}
    \left(Q_m(\mathbf{s}_b,\mathbf{a}_b|\zeta_m)-y_b\right)^2,
    \label{eq:critic_loss}
\end{equation}
where $B$ is the mini-batch size, $b$ indexes the sampled transitions, $y_b$ is computed from \eqref{eq:td3_target} for the $b$-th sampled transition, and $m\in\{1,2\}$ indexes the critics. Every two critic updates, the actor is updated through the feasibility mapping using the first critic:
\begin{subequations}
\begin{align}
    \mathcal{J}(\omega)&=\frac{1}{B}\sum_{b=1}^{B}
    Q_1\!\left(\mathbf{s}_b,
    \Pi_{\mathcal{A}}(\mu(\mathbf{s}_b|\omega))\middle|\zeta_1\right),
    \label{eq:actor_objective}\\
    \nabla_{\omega}\mathcal{J}&\approx\frac{1}{B}\sum_{b=1}^{B}
    \left.\nabla_{\mathbf{a}}Q_1(\mathbf{s}_b,\mathbf{a}|\zeta_1)
    \right|_{\mathbf{a}=\Pi_{\mathcal{A}}(\mu(\mathbf{s}_b|\omega))}\nonumber\\
    &\quad\times
    \mathbf{J}_{\Pi}(\mu(\mathbf{s}_b|\omega))
    \nabla_{\omega}\mu(\mathbf{s}_b|\omega).
    \label{eq:policy_gradient}
\end{align}
\end{subequations}
Here, $\mathbf{J}_{\Pi}$ is the Jacobian of the feasibility mapping. For the rectangular FA movement regions used in the simulations, $\Pi_{\mathcal{A}}$ is affine inside the normalized action box, and this Jacobian is constant.

The chain rule in \eqref{eq:policy_gradient} is the key actor step. The critic supplies the local slope of the estimated value with respect to a power or coordinate, $\mathbf{J}_{\Pi}$ converts that slope into the normalized action coordinates emitted by the actor, and $\nabla_{\omega}\mu$ converts it into a change in network weights. During this actor step, $\zeta_1$ is held fixed while only the actor parameters $\omega$ are changed. As in standard TD3, the actor is optimized against $Q_1$ alone, while the minimum of the two critics is reserved for constructing the conservative Bellman target, which avoids making the policy gradient switch nonsmoothly between two critic surfaces. The soft update of the target network parameters is given by
\begin{subequations}
    \begin{align}
    \zeta_m' = \tau\zeta_m+(1-\tau)\zeta_m',\\
    \omega' = \tau\omega+(1-\tau)\omega',
    \label{eq:soft_update}
\end{align}
\end{subequations}
where $\tau\ll1$ is the soft update coefficient. This operation is an exponential moving average, so the targets follow the learned networks without inheriting every abrupt mini-batch update. Algorithm~\ref{alg:td3} summarizes the complete procedure.

\begin{algorithm}[!t]
    \caption{TD3 for FA-enhanced maritime D2D}
    \label{alg:td3}
    \begin{algorithmic}[1]
        \STATE Initialize $\mu$, $Q_1$, and $Q_2$, copy their parameters to the target networks $\mu'$, $Q_1'$, and $Q_2'$, and initialize the replay buffer $\mathcal{D}$.
        \STATE Construct $\mathbf{s}$, set $\mathcal{R}_{\mathrm{best}}\leftarrow-\infty$, and set $\mathbf{a}_{\mathrm{best}}\leftarrow\varnothing$.
        \FOR{$i=1,\ldots,T_{\mathrm{tot}}$}
        \STATE Generate a projected exploratory action using \eqref{eq:td3_action}.
        \STATE Compute the channels, SINRs, rates, and reward $r_i$.
        \STATE Store $(\mathbf{s}_i,\mathbf{a}_i,r_i,\mathbf{s}_{i+1})$ in $\mathcal{D}$.
        \IF{$\mathrm{card}(\mathcal{D})\ge N_{\mathrm{start}}$ and $i$ is a multiple of $f_{\mathrm{u}}$}
        \STATE Perform $N_{\mathrm{g}}$ gradient-update rounds: sample a mini-batch, form the targets using \eqref{eq:target_smoothing} and \eqref{eq:td3_target}, and update both critics using \eqref{eq:critic_loss}.
        \IF{$i\ge N_{\mathrm{actor}}$ and the critic-update count is a multiple of 2}
        \STATE Update the actor using \eqref{eq:policy_gradient} and the target networks using \eqref{eq:soft_update}.
        \ENDIF
        \ENDIF
        \IF{a scheduled evaluation is due}
        \STATE Evaluate $\Pi_{\mathcal{A}}(\mu(\mathbf{s}|\omega))$ without exploration noise and update $(\mathbf{a}_{\mathrm{best}},\mathcal{R}_{\mathrm{best}})$ only if all original constraints hold and the sum-rate improves.
        \ENDIF
        \ENDFOR
        \STATE Evaluate $\Pi_{\mathcal{A}}(\mu(\mathbf{s}|\omega))$ without exploration noise and update the archive if it is feasible and improves $\mathcal{R}_{\mathrm{sum}}$.
        \STATE Output $\mathbf{a}_{\mathrm{best}}=[\mathbf{p}^T,\mathbf{u}^T,\mathbf{v}^T]^T$, or show that no feasible action was found.
    \end{algorithmic}
\end{algorithm}

\subsection{COMPUTATIONAL COMPLEXITY}
\label{sec:complexity}

Assume that each desired channel and each inter-pair interference channel contains $L$ propagation paths. Both the actor and each critic have two fully connected hidden layers with $H_\text{hidden}$ neurons each. With $N_{\mathrm{s}}=6K^2L+6K$, let $C_{\mu}$ and $C_Q$ denote the leading multiply-accumulate counts for one forward pass of the actor and of one critic, respectively. They are given by
\begin{subequations}
    \begin{align} C_{\mu}&=N_{\mathrm{s}}H_\text{hidden}+H_\text{hidden}^2+5KH_\text{hidden},\label{eq:actor_cost}\\
 C_Q&=(N_{\mathrm{s}}+5K)H_\text{hidden}+H_\text{hidden}^2+H_\text{hidden}.\label{eq:critic_cost}
\end{align}
\end{subequations}
Biases and element-wise activations add lower-order work. Evaluating all position-dependent channels and rates costs $\mathcal{O}(K^2L)$, and the rectangular feasibility mapping costs $\mathcal{O}(K)$. A batch of $B$ samples entails $\mathcal{O}(B(C_{\mu}+C_Q))$ work per TD3 update, including forward and backward passes. The two online critics, two target critics, target actor, and delayed actor step affect constants. With $T_{\mathrm{tot}}$ training environment steps and $U$ gradient-update rounds, total optimization work is
$
 \mathcal{O}\left(T_{\mathrm{tot}}(C_{\mu}+K^2L)+UB(C_{\mu}+C_Q)\right).
$ For the stated update schedule, $U$ is approximately $N_{\mathrm{g}}\max\{T_{\mathrm{tot}}-N_{\mathrm{start}},0\}/f_{\mathrm{u}}$. A conventional replay implementation that stores both states uses
$O\!\left(M(2N_{\mathrm{s}}+5K+1)\right)$ scalars, where $M$ is the replay buffer capacity. While, the online and target networks use $\mathcal{O}(C_{\mu}+C_Q)$ parameters up to constant factors. Identical fixed contexts could be shared to reduce replay storage. These storage counts exclude mini-batch activations and optimizer workspaces. $
 \mathcal{O}\left(T_{\mathrm{tot}}(C_{\mu}+K^2L)+UB(C_{\mu}+C_Q)\right)
$ accounts for training interactions and gradient updates.

For comparison, exhaustive search over $G$ levels per scalar decision evaluates $G^{5K}$ candidates at a cost of $\mathcal{O}(G^{5K}K^2L)$. For fixed $H_\text{hidden}$ and $L$, the actor/critic input cost and the channel evaluation grow quadratically with $K$, whereas the action dimension grows linearly. After training, one actor inference costs $\mathcal{O}(C_{\mu})$.

\begin{figure*}[!t]
	
	\centering
	
	\subfloat[Training, $P_{\max}=0.5$~W\label{fig:p05_train}]{%
		\includegraphics[width=0.228\textwidth]{\detokenize{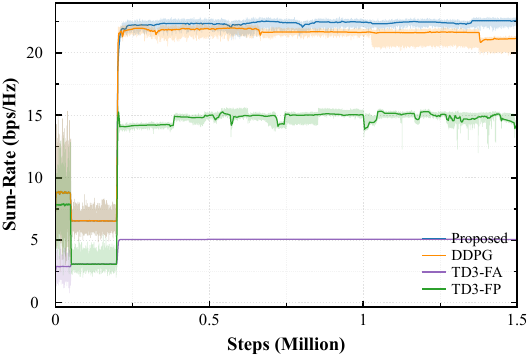}}%
	}\hfill
	\subfloat[Training, $P_{\max}=1.0$~W\label{fig:p10_train}]{%
		\includegraphics[width=0.228\textwidth]{\detokenize{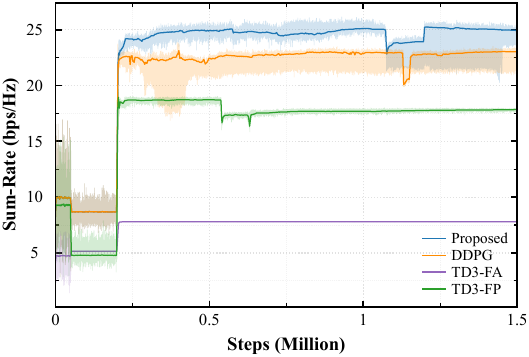}}%
	}\hfill
	\subfloat[Training, $P_{\max}=1.5$~W\label{fig:p15_train}]{%
		\includegraphics[width=0.228\textwidth]{\detokenize{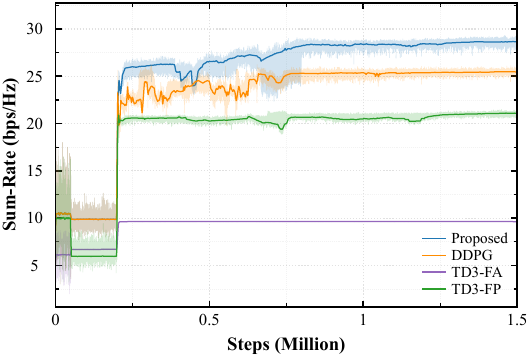}}%
	}\hfill
	\subfloat[Training, $P_{\max}=2.0$~W\label{fig:p20_train}]{%
		\includegraphics[width=0.228\textwidth]{\detokenize{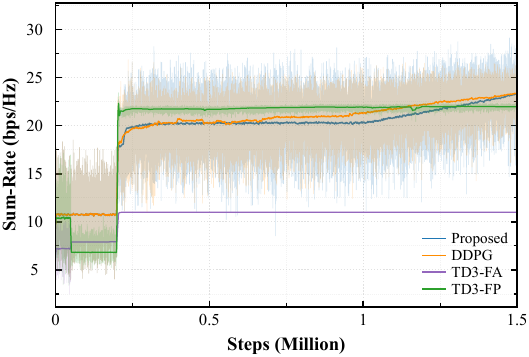}}%
	}
	
	\vspace{0.15em}
	
	\subfloat[Evaluation, $P_{\max}=0.5$~W\label{fig:p05_evaluation}]{%
		\includegraphics[width=0.228\textwidth]{\detokenize{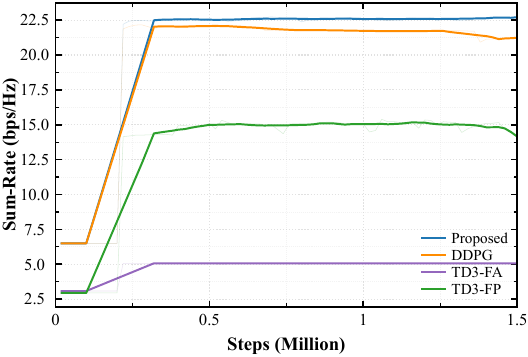}}%
	}\hfill
	\subfloat[Evaluation, $P_{\max}=1.0$~W\label{fig:p10_evaluation}]{%
		\includegraphics[width=0.228\textwidth]{\detokenize{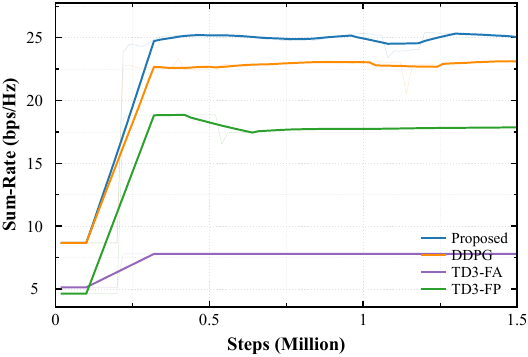}}%
	}\hfill
	\subfloat[Evaluation, $P_{\max}=1.5$~W\label{fig:p15_evaluation}]{%
		\includegraphics[width=0.228\textwidth]{\detokenize{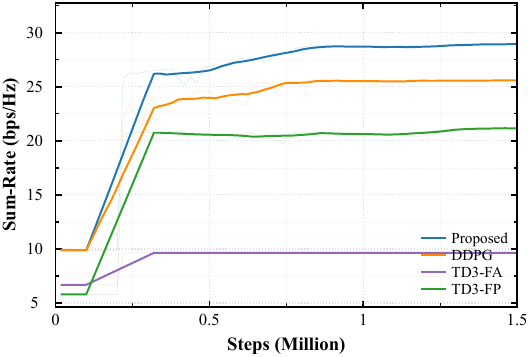}}%
	}\hfill
	\subfloat[Evaluation, $P_{\max}=2.0$~W\label{fig:p20_evaluation}]{%
		\includegraphics[width=0.228\textwidth]{\detokenize{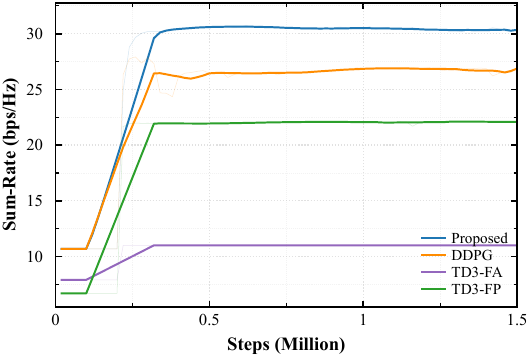}}%
	}
	
	\vspace{0.15em}
	
	\subfloat[Sum-rate comparison over varying $P_{\max}$.\label{fig:performance_comparison_power}]{%
		\includegraphics[width=0.47\textwidth]{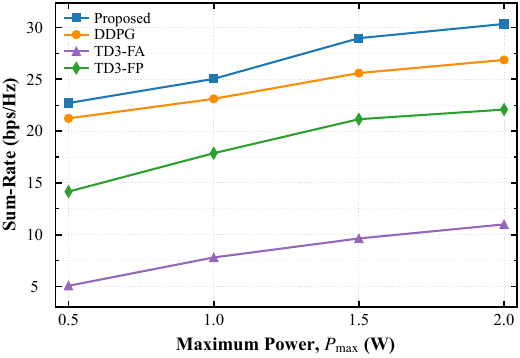}%
	}\hfill
	\subfloat[Gain comparison over varying $P_{\max}$.\label{fig:performance_gain_power}]{%
		\includegraphics[width=0.47\textwidth]{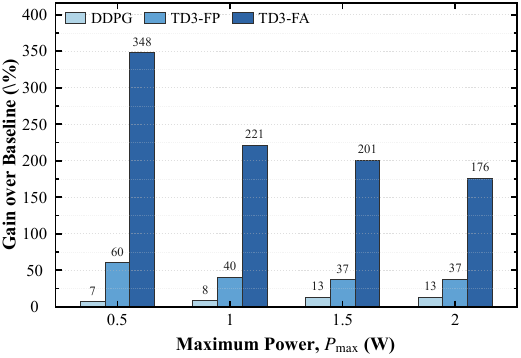}%
	}
	
	\caption{Performance under different maximum transmit powers: (a)--(d) training and (e)--(h) noise-free evaluation trajectories of the proposed algorithm and the baselines, and (i) best sum-rate and (j) relative gains.}
	\label{fig:power_sweep}
\end{figure*}

\begin{figure*}[!t]

    \centering

    \subfloat[Training, $K=3$\label{fig:k3_train}]{%
        \includegraphics[width=0.232\textwidth]{\detokenize{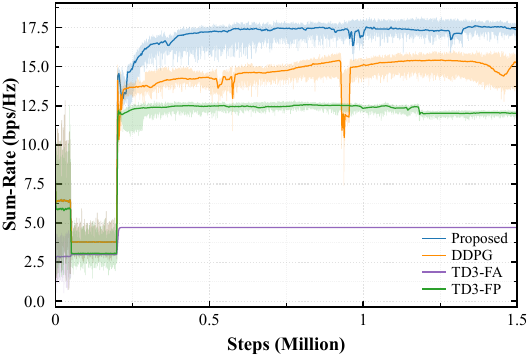}}%
    }\hfill
    \subfloat[Training, $K=4$\label{fig:k4_train}]{%
        \includegraphics[width=0.232\textwidth]{\detokenize{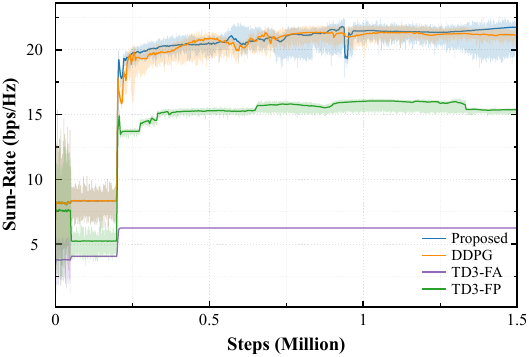}}%
    }\hfill
    \subfloat[Training, $K=5$\label{fig:k5_train}]{%
        \includegraphics[width=0.232\textwidth]{\detokenize{F3/fasic_k5_train_limited.pdf}}%
    }\hfill
    \subfloat[Training, $K=6$\label{fig:k6_train}]{%
        \includegraphics[width=0.232\textwidth]{\detokenize{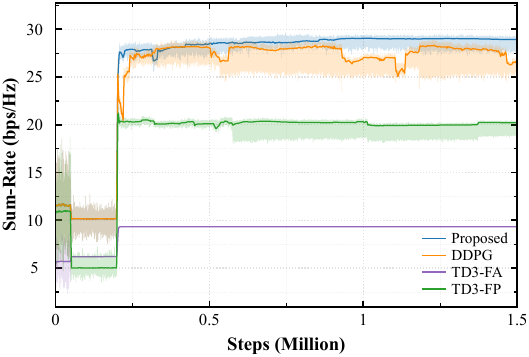}}%
    }

    \vspace{0.15em}

    \subfloat[Evaluation, $K=3$\label{fig:k3_evaluation}]{%
        \includegraphics[width=0.232\textwidth]{\detokenize{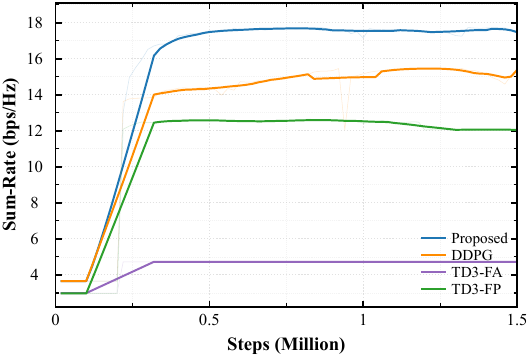}}%
    }\hfill
    \subfloat[Evaluation, $K=4$\label{fig:k4_evaluation}]{%
        \includegraphics[width=0.232\textwidth]{\detokenize{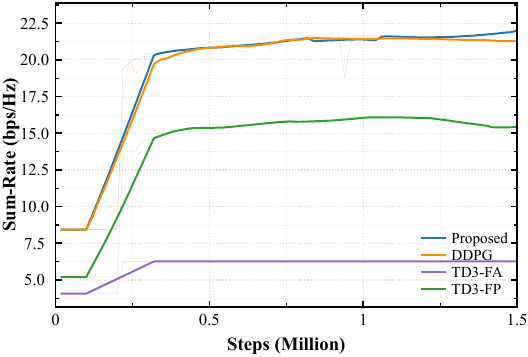}}%
    }\hfill
    \subfloat[Evaluation, $K=5$\label{fig:k5_evaluation}]{%
        \includegraphics[width=0.232\textwidth]{\detokenize{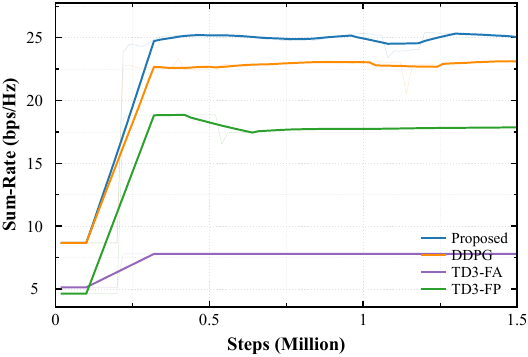}}%
    }\hfill
    \subfloat[Evaluation, $K=6$\label{fig:k6_evaluation}]{%
        \includegraphics[width=0.232\textwidth]{\detokenize{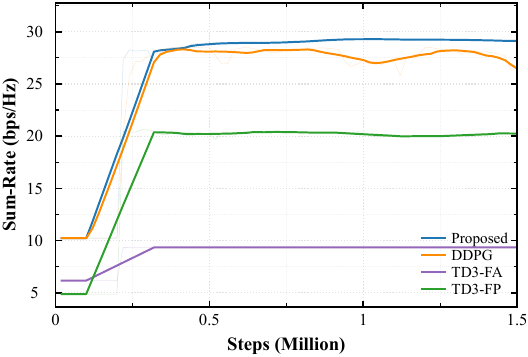}}%
    }
	
	\vspace{0.15em}
	
	\subfloat[Sum-rate comparison over varying $K$.\label{fig:performance_comparison_number}]{%
        \includegraphics[width=0.47\textwidth]{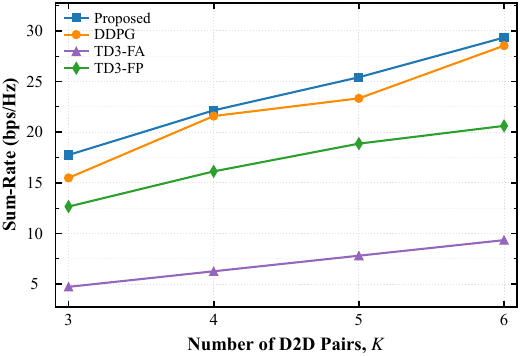}%
    }\hfill
    \subfloat[Gain comparison over varying $K$.\label{fig:performance_gain_number}]{%
        \includegraphics[width=0.47\textwidth]{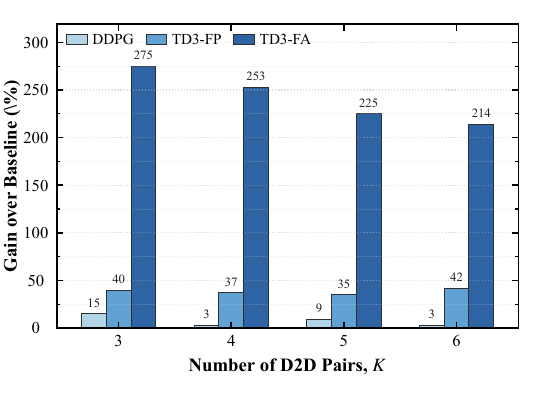}%
    }
	
	\caption{Performance for different numbers of D2D pairs: (a)--(d) training and (e)--(h) noise-free evaluation trajectories of the proposed algorithm and the baselines, and (i) best sum-rate and (j) relative gains.}
	\label{fig:pair_count}
\end{figure*}

\begin{figure*}[!t]
	
	\centering
	
	\subfloat[Training, $1.5\lambda\times1.5\lambda$\label{fig:L1_train}]{%
		\includegraphics[width=0.228\textwidth]{\detokenize{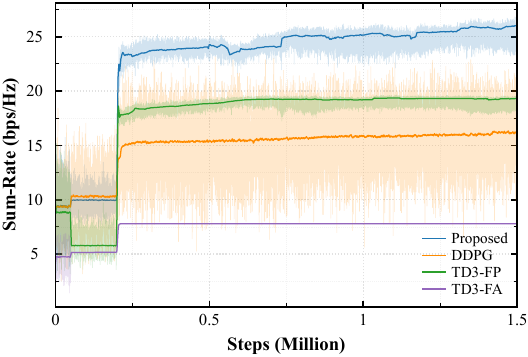}}%
	}\hfill
	\subfloat[Training, $2\lambda\times2\lambda$\label{fig:L2_train}]{%
		\includegraphics[width=0.228\textwidth]{\detokenize{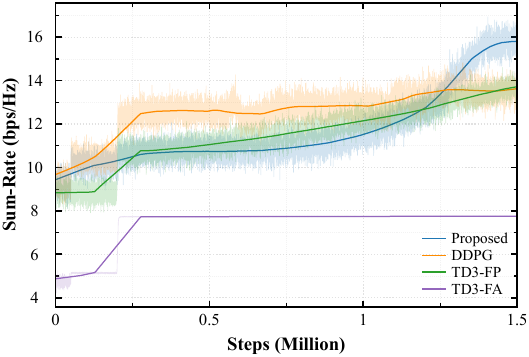}}%
	}\hfill
	\subfloat[Training, $2.5\lambda\times2.5\lambda$\label{fig:L3_train}]{%
		\includegraphics[width=0.228\textwidth]{\detokenize{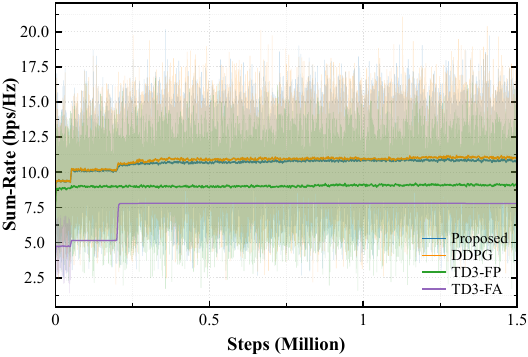}}%
	}\hfill
	\subfloat[Training, $3\lambda\times3\lambda$\label{fig:L4_train}]{%
		\includegraphics[width=0.228\textwidth]{\detokenize{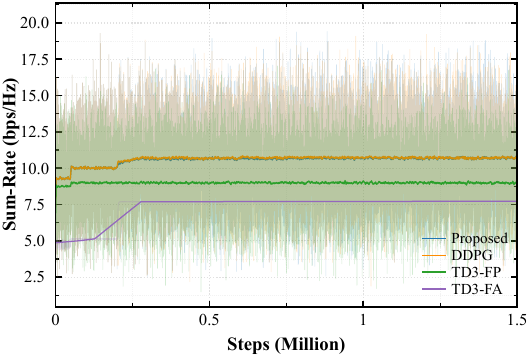}}%
	}
	
	\vspace{0.15em}
	
	\subfloat[Evaluation, $1.5\lambda\times1.5\lambda$ \label{fig:L1_evaluation}]{%
		\includegraphics[width=0.228\textwidth]{\detokenize{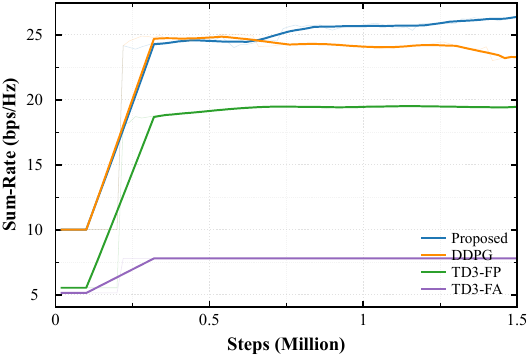}}%
	}\hfill
	\subfloat[Evaluation, $2\lambda\times2\lambda$\label{fig:L2_evaluation}]{%
		\includegraphics[width=0.228\textwidth]{\detokenize{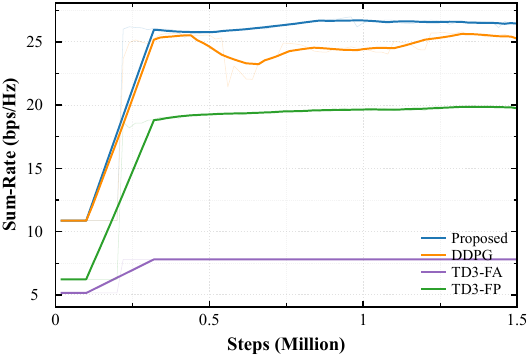}}%
	}\hfill
	\subfloat[Evaluation, $2.5\lambda\times2.5\lambda$\label{fig:L3_evaluation}]{%
		\includegraphics[width=0.228\textwidth]{\detokenize{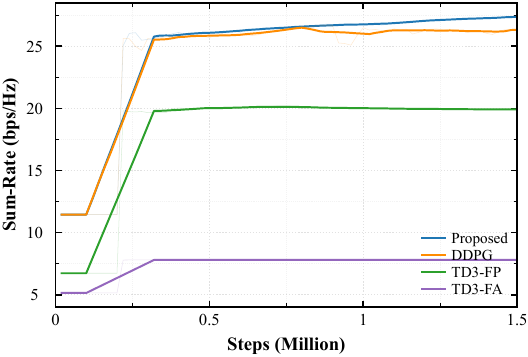}}%
	}\hfill
	\subfloat[Evaluation, $3\lambda\times3\lambda$\label{fig:L4_evaluation}]{%
		\includegraphics[width=0.228\textwidth]{\detokenize{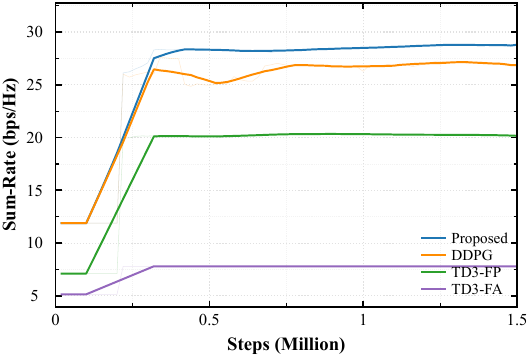}}%
	}
	
	\vspace{0.15em}
	
	\subfloat[Sum-rate comparison over varying FA movement region sizes.\label{fig:performance_comparison_L}]{%
		\includegraphics[width=0.47\textwidth]{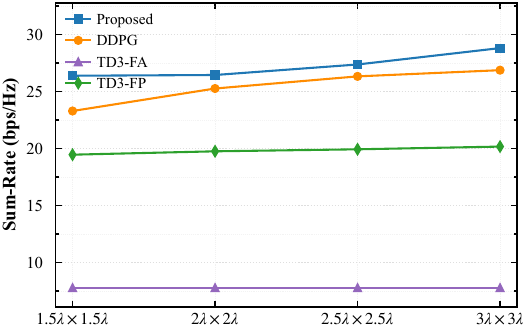}%
	}\hfill
	\subfloat[Gain comparison over varying FA movement region sizes.\label{fig:performance_gain_L}]{%
		\includegraphics[width=0.47\textwidth]{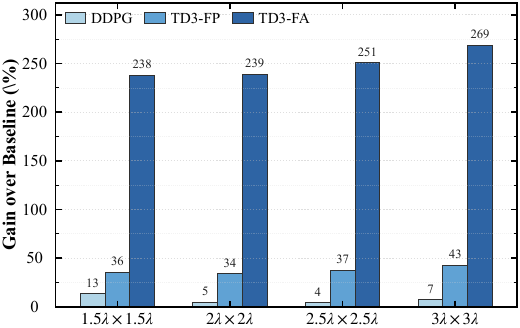}%
	}
	
	\caption{Performance under different FA movement region sizes: (a)--(d) training and (e)--(h) noise-free evaluation trajectories of the proposed algorithm and the baselines, and (i) best sum-rate and (j) relative gains.}
	\label{fig:aperture}
\end{figure*}

\section{SIMULATION RESULTS}
\label{sec:simulations}

This section first describes the simulation setup and the baselines, and then discusses the resulting performance.

\begin{table}[!t]
\centering
\caption{Main learning parameters.}
\label{tab:learning_parameters}
\renewcommand{\arraystretch}{1.05}
\setlength{\tabcolsep}{3pt}
\normalsize
\begin{tabular}{@{}>{\raggedright\arraybackslash}p{1.55in}>{\raggedright\arraybackslash}p{1.77in}@{}}
\toprule
\textbf{Parameter} & \textbf{Value} \\
\midrule
\multicolumn{2}{@{}l}{\textbf{Network Configuration}} \\
\cmidrule{1-2}
Actor/ critic network & 2 hidden layers, 512 \\
Replay buffer $M$ & $5\times10^{5}$ transitions \\
Mini batch $B$ & 4096 \\
Discount factor & 0.99 \\
Soft update coefficient & $2\times10^{-4}$ \\
Target policy noise & 0.01 \\
Target noise clip & 0.025 \\
TD3 policy delay & 2 \\
\addlinespace[4pt]
\cmidrule{1-2}
\multicolumn{2}{@{}l}{\textbf{Training and Evaluation Configuration}} \\
\cmidrule{1-2}
Replay warm-up & $5\times10^{4}$ transitions \\
Actor learning start & $2\times10^{5}$ steps \\
Update interval & 10 \\
Updates per interval & 1 \\
Episode length & 50 steps \\
Training steps & $2\times10^{6}$ \\
Evaluation interval & $2\times10^{4}$ steps \\
Evaluation episodes & 100 \\
Exploration noise & Gaussian \\
\addlinespace[4pt]
\cmidrule{1-2}
\multicolumn{2}{@{}l}{\textbf{Adaptive Learning Rate and Early Stop}} \\
\cmidrule{1-2}
Learning rate warm-up & $2\times10^{5}$ steps \\
Learning rate decay factor & 0.75 \\
Initial learning rate & $2\times10^{-5}$ \\
Minimum learning rate & $3\times10^{-6}$ \\
Initial noise std & 0.1 \\
Minimum noise std & 0.04 \\
Noise hold/ anneal & 0.5 / 0.5 \\
Actor patience & 10 evaluations \\
Critic patience & 100 checks \\
Critic check interval & 1000 steps \\
Improvement threshold & 0.002 \\
\bottomrule
\end{tabular}
\end{table}

\subsection{SETUP AND BASELINES}

\label{sec:setup}

Unless stated otherwise, the simulations consider $K$ maritime D2D pairs deployed over the ocean surface, where the FA of each node moves in a horizontal plane at a fixed height $H^{\mathrm t}=H^{\mathrm r}=2$~m above the mean sea surface. The FA movement region of each node is a square with a default size of $1\lambda$. The default maximum transmit power is $P_{\max}=1$~W, the carrier wavelength is $\lambda=0.375$~m, each link has $L=2$ paths, the Tx--Rx distance is $5$~m, the pair-center distance is $15$~m, the reference distance is $d_0=1$~m, the path-loss exponent is $\eta=2$, the normalized noise power is $\sigma_k^2=10^{-3}$, the minimum rate is $0.1$~bit/s/Hz, and the QoS penalty coefficient is $\beta=10$. The RMS wave height is $\sigma_h=0.01$~m. The reflection coefficient is evaluated for vertical polarization with a seawater relative permittivity of $\epsilon_r=81$.

Every link contains a direct path and a specular sea-surface reflection. The azimuths of the arrival and departure directions are drawn independently and uniformly from $[-\pi,\pi]$, while their elevation magnitudes follow the angle scale of \eqref{eq:grazing_angle}. Since both paths are present, the per-path gains are deterministic and fixed by the sea state rather than randomly drawn. For the link from $\mathrm{Tx}_j$ to $\mathrm{Rx}_k$,
\begin{subequations}
    \begin{align}
\alpha_{k,j,1}&=\sqrt{\Omega_{k,j}}\,e^{i\phi^{\mathrm{ref}}_{k,j,1}}\big/\sqrt{1+|\Gamma^{\mathrm{eff}}_{k,j}|^{2}}, \label{eq:alpha_direct}\\
\alpha_{k,j,2}&=\sqrt{\Omega_{k,j}}\,\Gamma^{\mathrm{eff}}_{k,j}\,e^{i\phi^{\mathrm{ref}}_{k,j,2}}\big/\sqrt{1+|\Gamma^{\mathrm{eff}}_{k,j}|^{2}}. \label{eq:alpha_specular}
\end{align}
\end{subequations}
In the notation of \eqref{eq:path_gain_decomposition}, the simulations therefore instantiate the coherent regime with a direct and a specular path with total link power $\Omega_{k,j}=(d_{k,j}/d_0)^{-\eta}$ and per-path weights $\Omega_{k,j,1}=\Omega_{k,j,2}=\Omega_{k,j}/(1+|\Gamma^{\rm eff}_{k,j}|^{2})$. The denominators in \eqref{eq:alpha_direct} and \eqref{eq:alpha_specular} ensure that $|\alpha_{k,j,1}|^2+|\alpha_{k,j,2}|^2=\Omega_{k,j}$, while the coherent channel power $|h_{k,j}|^2$ still varies with position through the cross term. Path $\ell=1$ carries the deterministic weight $1$, and path $\ell=2$ carries the deterministic weight $\Gamma^{\mathrm{eff}}_{k,j}$. Since $\theta^{\mathrm{gr}}_{k,j}=\arctan[(H^{\mathrm t}+H^{\mathrm r})/d_{k,j}]$, at this link distance we obtain $|\Gamma^{\mathrm{eff}}_{k,j}|\approx0.7$, so that the direct path carries about two-thirds of the total individual path power and the specular path carries the remaining one-third. The wavelength corresponds to a carrier frequency $f_c=c_0/\lambda\simeq800$~MHz, where $c_0$ is the speed of light. This sub-GHz maritime setting differs from the 60-GHz setting implied by a $0.005$~m wavelength. With this path-loss exponent, the distance attenuation $\Omega_{k,j}=(d_{k,j}/d_0)^{-\eta}$ thus follows a normalized free-space-like spreading law.

The simulations run on an AMD Ryzen~9 9950X CPU and an NVIDIA RTX Pro~6000 96-GB GPU\@. The main learning parameters are listed in Table~\ref{tab:learning_parameters}. At each evaluation checkpoint, with the network parameters frozen and identical initial layout and channel realization, the 100 noise-free episodes are identical and the best feasible action is retained. We compare the proposed TD3-based joint optimizer with the following three baselines.

\textbf{DDPG} uses the same state, action, reward, network sizes, and training protocol as the proposed algorithm, but replaces the TD3 update with a single-critic DDPG update, i.e., without clipped double-$Q$ targets, delayed policy updates, or target-policy smoothing \cite{ddpg}. This baseline isolates the combined effect of the three TD3 stabilization mechanisms under a common protocol.

\textbf{TD3-FA} fixes every transmit and receive FA at the center of its FA movement region throughout a run and optimizes only the transmit power, consistent with the TD3-based D2D resource-allocation setting in \cite{MSRA}. It provides a center-position reference for evaluating the benefit of FA position optimization.

\textbf{TD3-FP} fixes every transmit power at $0.25P_{\max}$ and optimizes only the transmit and receive FA positions, thereby providing a fixed-power reference for evaluating the benefit of power optimization.

\subsection{RESULTS AND DISCUSSION}
\label{sec:results}

Fig.~\ref{fig:power_sweep}\textcolor{red}{(a)--(h)} compares training and noise-free evaluation for $K=5$ and $P_{\max}=0.5, 1.0, 1.5, 2.0$~W, while panels~\textcolor{red}{(i)} and~\textcolor{red}{(j)} summarize the best sum-rate and the relative gains over the same sweep. The proposed algorithm attains the highest sum-rate at every maximum transmit power, followed by DDPG, TD3-FP, and TD3-FA, and this ranking is preserved when exploration stops and the policies are evaluated without noise. Two phenomena stand out. First, every scheme improves as $P_{\max}$ grows, because a larger maximum transmit power enlarges the feasible set of P1 and therefore cannot lower its optimum. The improvement is not proportional to $P_{\max}$, since the additional power also raises cross-link interference. Second, the margin over TD3-FA is far larger than those over DDPG and TD3-FP, because moving an FA changes the phases of the impinging paths and different projected directions shift them differently, so that the coherent gain of every desired and cross-link link can be reshaped. At $P_{\max}=2$~W, TD3 improves on DDPG by about 13\%. The gains over DDPG, TD3-FP, and TD3-FA are 7\%, 60\%, and 348\% at $P_{\max}=0.5$~W, 8\%, 40\%, and 221\% at $1.0$~W, 13\%, 37\%, and 201\% at $1.5$~W, and 13\%, 37\%, and 176\% at $2.0$~W. The persistent gain over TD3-FA nevertheless supports the benefit of FA position adaptation.

Fig.~\ref{fig:pair_count}\textcolor{red}{(a)--(h)} shows training and noise-free evaluation for $K=3, 4, 5, 6$ at $P_{\max}=1.0$~W, and panels~\textcolor{red}{(i)} and~\textcolor{red}{(j)} give the best sum-rate and the relative gains. The ranking is the same as in the power sweep. The proposed algorithm is highest at every $K$, followed by DDPG, TD3-FP, and TD3-FA, and its advantage persists in noise-free evaluation. The sum-rate grows with $K$ because the additional desired links outweigh the added cross-link interference, and the proposed algorithm achieves the largest sum-rate at every $K$, which indicates that joint power and position adaptation handles this tradeoff better than either ablation. For $K=3, 4, 5, 6$, the gains over DDPG are 15\%, 3\%, 9\%, and 3\%, over TD3-FP 40\%, 37\%, 35\%, and 42\%, and over TD3-FA 275\%, 253\%, 225\%, and 214\%, respectively. The gain over TD3-FA is the largest in every case, although its percentage decreases as $K$ grows, since the fixed-position baseline also benefits from the added desired links. Position adaptation therefore remains the dominant factor, with a relative margin that narrows as the network densifies.

Fig.~\ref{fig:aperture}\textcolor{red}{(a)--(h)} varies the FA movement region size over $1.5, 2, 2.5$, and $3$ wavelengths, and panels~\textcolor{red}{(i)} and~\textcolor{red}{(j)} summarize the best sum-rate and the relative gains. The proposed algorithm attains the highest sum-rate at every tested size. TD3-FA improves only marginally, since its antennas remain at the center of the FA movement region. Consequently, the sum-rate increases with wavelength, while the gains over TD3-FA are 238\%, 239\%, 251\%, and 269\%, making this baseline the most sensitive to the FA movement region size. The gains over DDPG are 13\%, 5\%, 4\%, and 7\%, and those over TD3-FP are 36\%, 34\%, 37\%, and 43\%, at $1.5, 2, 2.5$, and $3$ wavelengths, respectively. These gains are smaller than those over TD3-FA and vary nonmonotonically with the region size, which reflects differences in their optimizers and in the fixed-power assumption of TD3-FP. Although four points do not establish an asymptotic law, the ordering is consistent across the sweep and confirms that optimizing FA positions is more important than optimizing transmit power, which highlights the role of FA position adaptation.

\section{CONCLUSION}
\label{sec:conclusion}

This paper studied an interference-limited FA-enhanced maritime D2D network, where buoys and autonomous surface vessels share spectrum over the sea. We formulated sum-rate maximization under power, FA movement region, and minimum rate constraints, using a position-dependent over-sea wireless channel model with direct, specular, and diffuse paths. We cast the penalized problem as an MDP and solved it with TD3, using a feasibility mapping, clipped double-$Q$ targets, delayed policy updates, and target-policy smoothing. Simulations show consistent gains over DDPG, TD3-FP, and TD3-FA for different numbers of D2D pairs, maximum transmit powers, and FA movement region sizes. The results highlight the importance of spatial adaptation, with FA position optimization contributing more to sum-rate improvement than transmit-power optimization in the considered scenarios. Building on these findings, future work will extend the framework to account for channel evolution, wave-induced motion, sea-state variation, movement energy consumption, switching delays, and imperfect CSI.


\bibliographystyle{IEEEtran}
\bibliography{OJ-COMS_pub}

\begin{IEEEbiography}[{\includegraphics[width=1in,height=1.25in,clip,keepaspectratio]{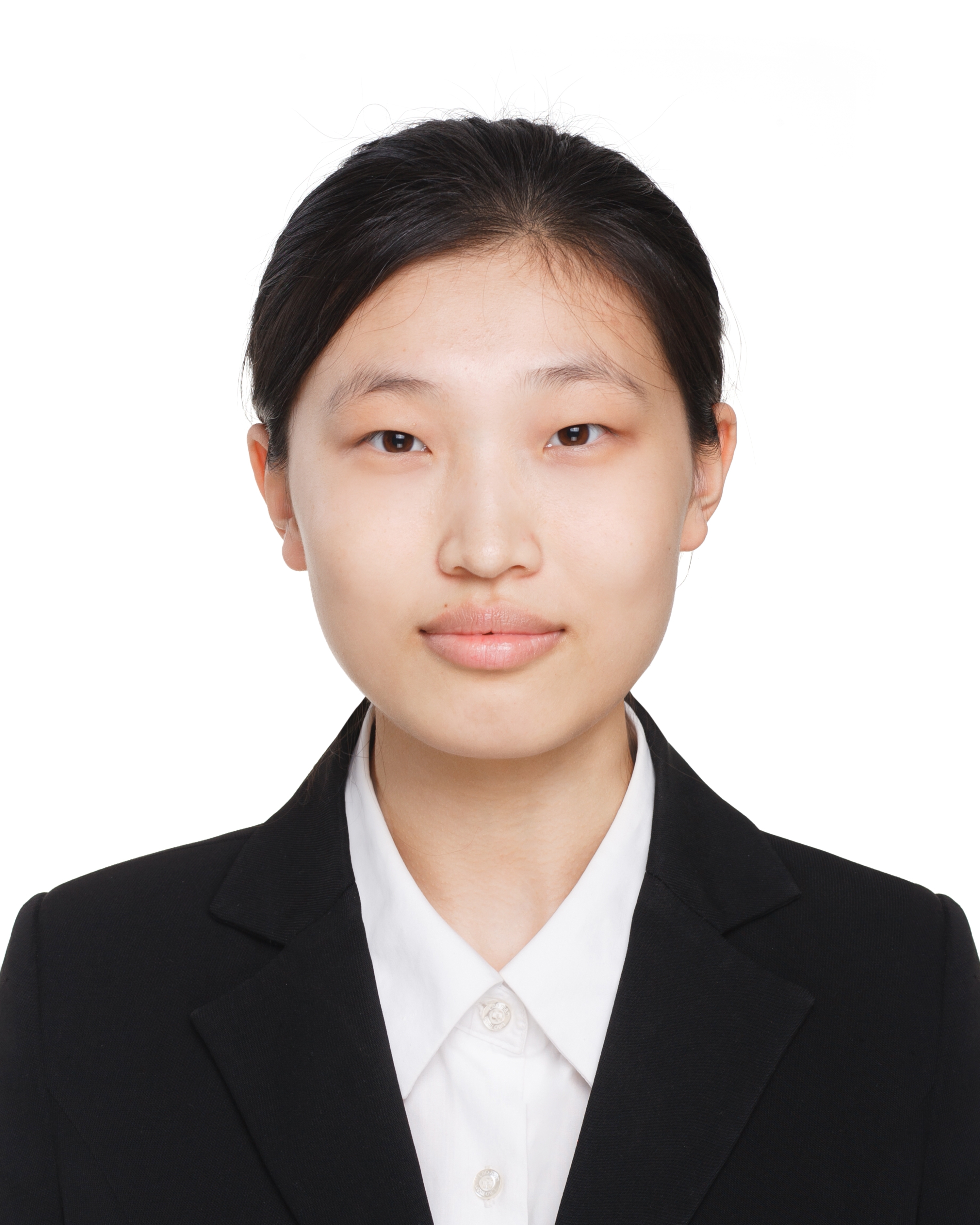}}]
{YANFEI SU}~received the B.S. degree in communication engineering from Harbin Institute of Technology (HIT), Weihai, China. She is currently pursuing the M.S. degree in information and communication engineering with HIT, Shenzhen, China. Her research interests include fluid antenna systems and reinforcement learning.
\end{IEEEbiography}

\begin{IEEEbiography}[{\includegraphics[width=1in,height=1.25in,clip,keepaspectratio]{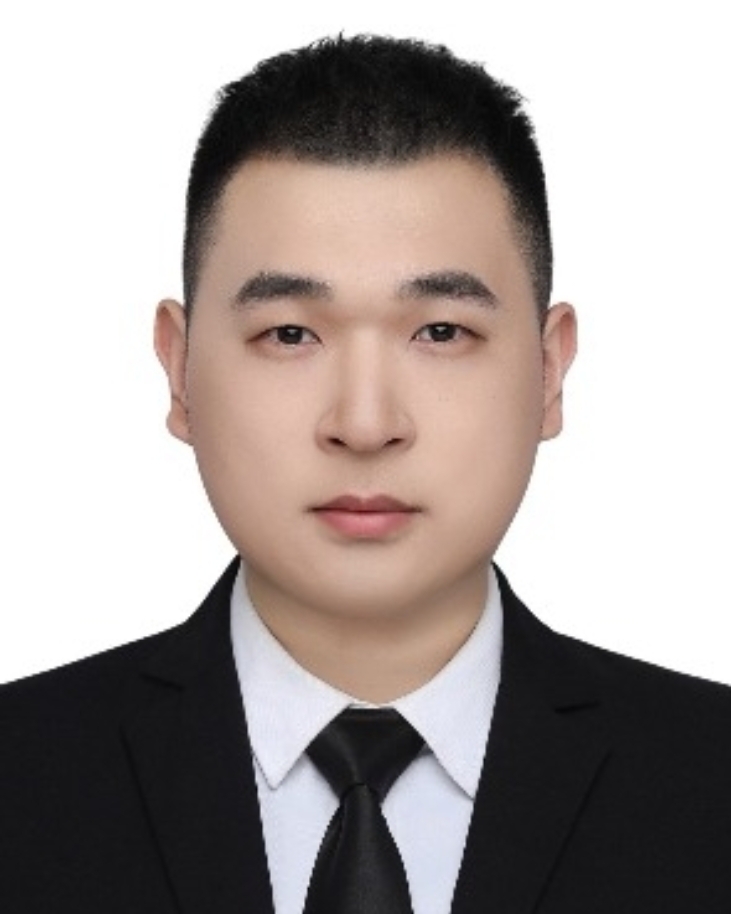}}]{YIFEI SUN}~(Member, IEEE) received the B.E. degree in communication engineering from the Southern University of Science and Technology (SUSTech) in 2019, and the joint Ph.D. degree from the Department of Computer Science, The University of Hong Kong, and the Department of Electrical and Electronic Engineering, SUSTech. He joined the Wireless Technology Laboratory, Huawei Technologies Corporation Ltd., in 2025, as a Post-Doctoral Researcher. His research interests include radio resource management, UAV tracking, wireless sensing, and integrated sensing and communications.
\end{IEEEbiography}

\begin{IEEEbiography}[{\includegraphics[width=1in,height=1.25in,clip,keepaspectratio]{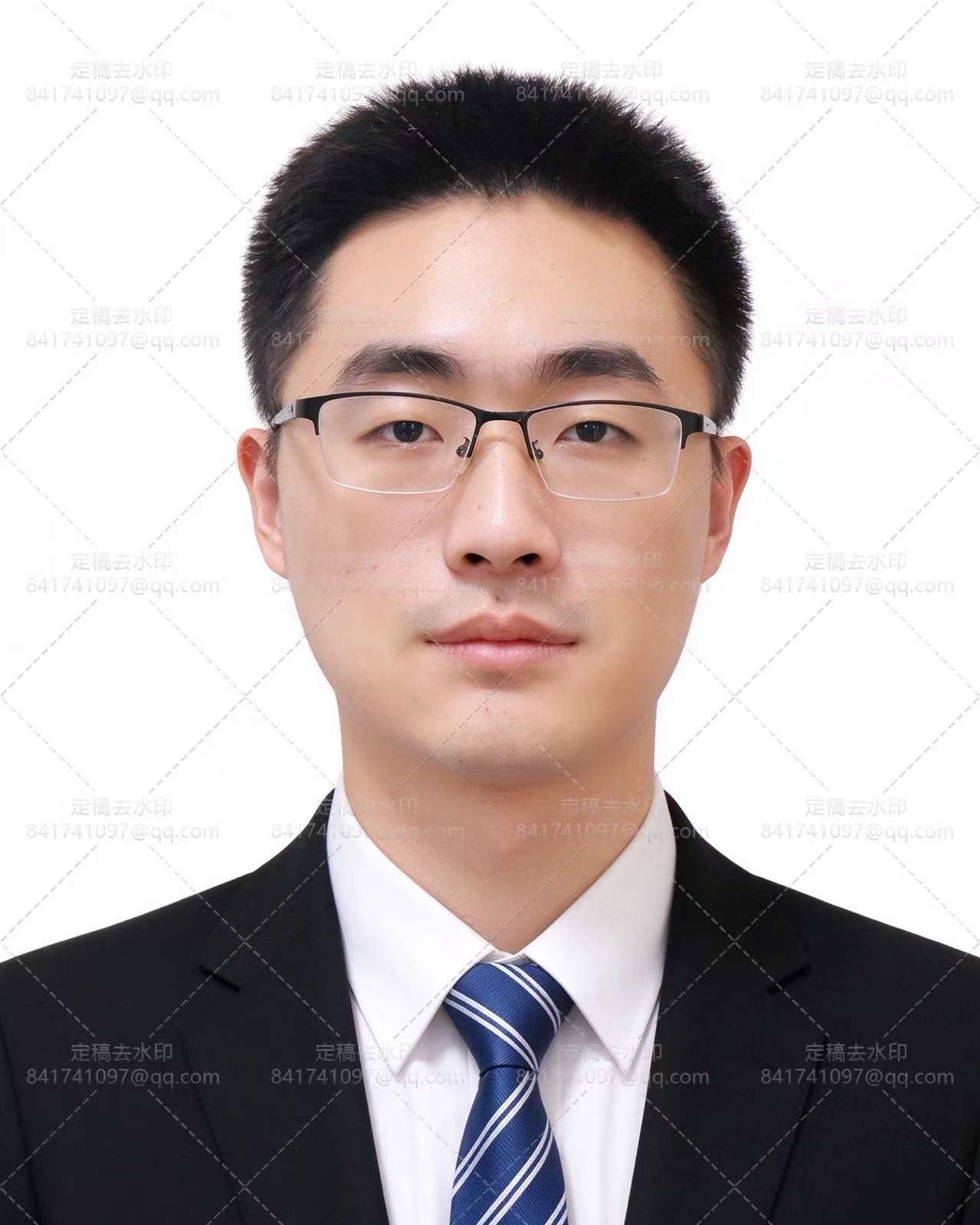}}] {BOJIE LV}~received the B.E. degree in communication engineering from the Southern University of Science and Technology (SUSTech), Shenzhen, China, in 2018, and the M.Phil. degree (Hons.) in information and communication engineering from Harbin Institute of Technology, Harbin, China, in 2020. He is currently pursuing the Ph.D. degree in mathematics with SUSTech. His research interests are in the area of stochastic optimization and resource allocation in the wireless networks.
\end{IEEEbiography}

\begin{IEEEbiography}[{\includegraphics[width=1in,height=1.25in,clip,keepaspectratio]{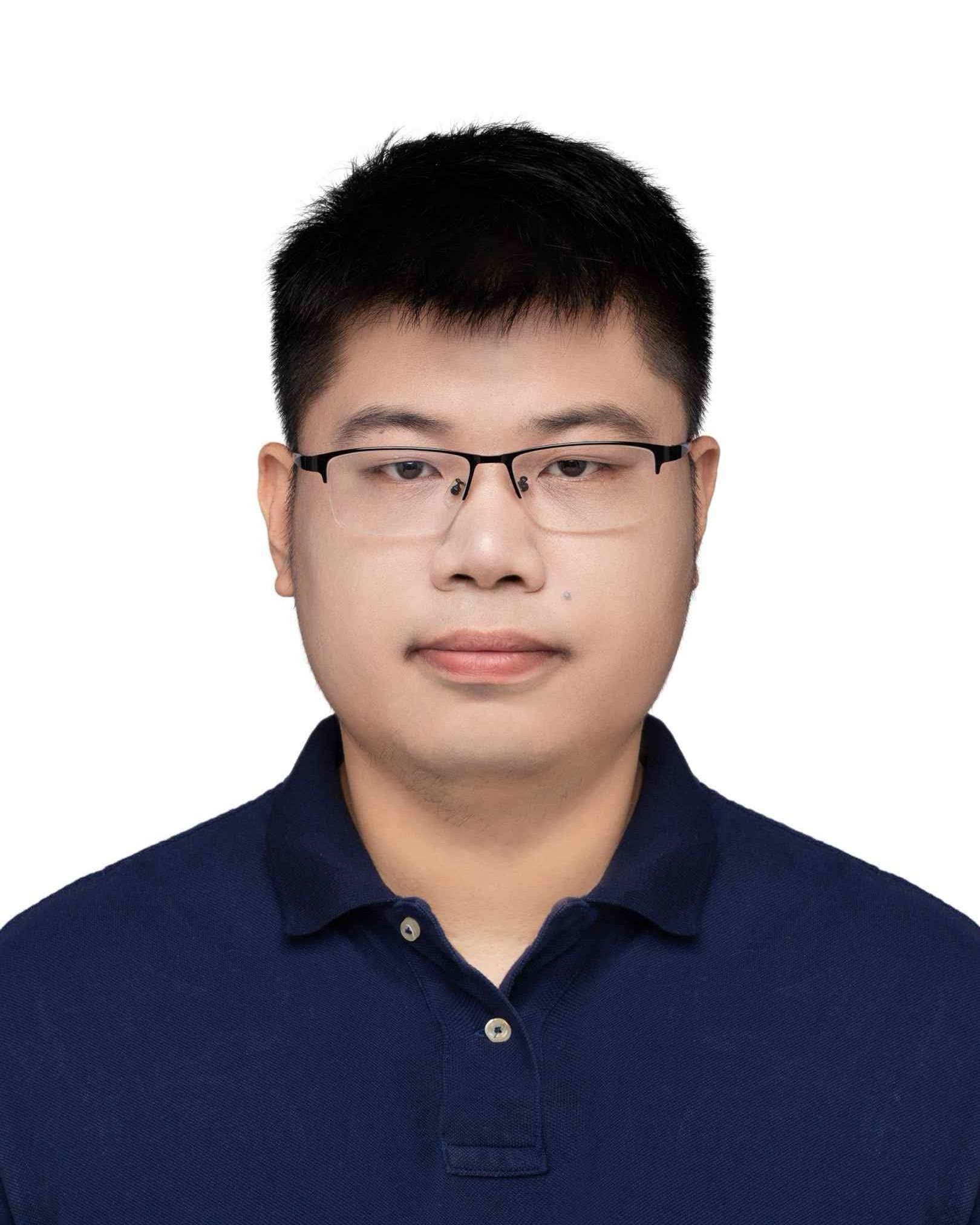}}]{TONG ZHANG}~(Member, IEEE) received the B.S. degree from Northwest University, Xi'an, China, in 2012, the M.S. degree from Beijing University of Posts and Telecommunications, Beijing, China, in 2015, and the Ph.D. degree in electronic engineering from The Chinese University of Hong Kong, Hong Kong, in 2020. He was a Post-Doctoral Fellow with the Southern University of Science and Technology from 2020 to 2022. He was a Lecturer with the Department of Electronic Engineering, Jinan University. He is currently an Assistant Professor with Harbin Institute of Technology, Shenzhen. His research interests include fluid antenna systems and reinforcement learning. He serves as an Editor for IEEE Wireless Communications Letters.
\end{IEEEbiography}

\begin{IEEEbiography}[{\includegraphics[width=1in,height=1.25in,clip,keepaspectratio]{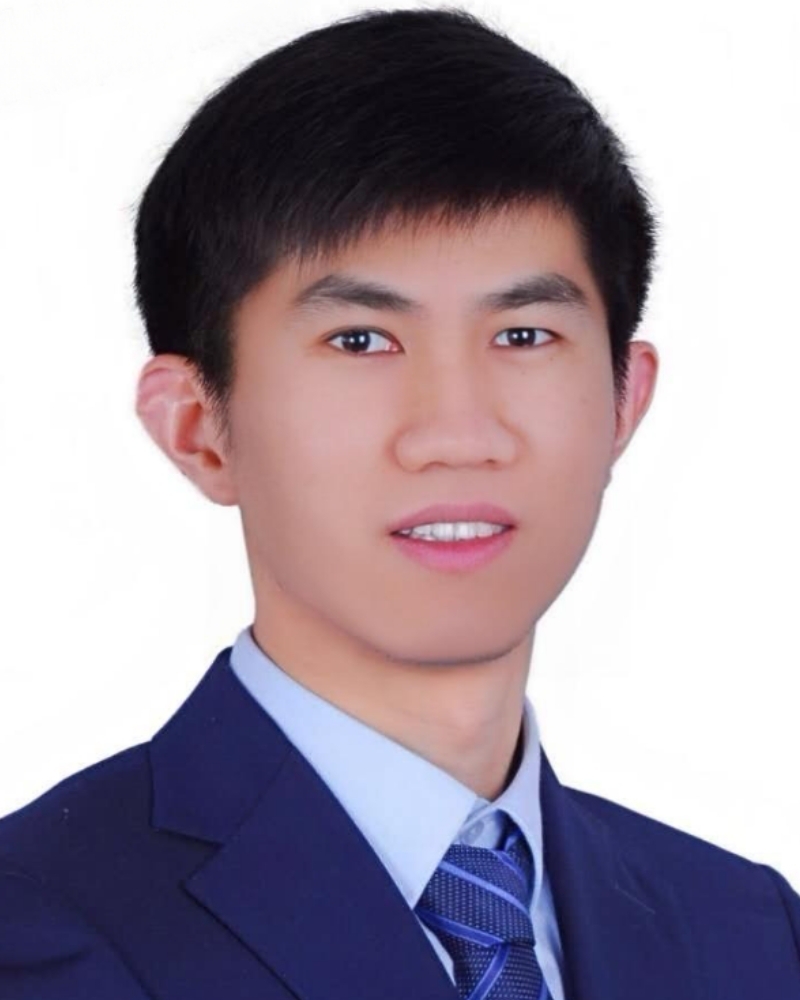}}]{WANLI NI}~(Member, IEEE) received the B.Eng. and Ph.D. degrees from Beijing University of Posts and Telecommunications (BUPT), China, in 2018 and 2023, respectively. He is currently an Assistant Professor with the School of Information and Communication Engineering, BUPT. From 2022 to 2023, he was a Visiting Student with Nanyang Technological University, Singapore. From 2023 to 2025, he was a Post-Doctoral Researcher with Tsinghua University, China. His research interests include federated learning, large AI models, multi-agent collaboration, semantic communication, and spectrum sensing. He was a recipient of the Outstanding Doctoral Dissertation Awards from China Education Society of Electronics (CESE) in 2023; the Excellent Graduate of Beijing in 2023. He received the National Scholarship in 2022 and 2021; the Best Paper Awards from ICTC 2026 and IEEE SAGC 2020; and the IEEE ComSoc Student Travel Grant from multiple international conferences, including IEEE INFOCOM, IEEE ICC, and IEEE GLOBECOM. He was recognized as an IEEE Exemplary Reviewer (four times), including IEEE Transactions on Communications in 2022, IEEE Communications Letters in 2022, and IEEE Wireless Communications Letters in 2023 and 2021.
\end{IEEEbiography}

\begin{IEEEbiography}[{\includegraphics[width=1in,height=1.25in,clip,keepaspectratio]{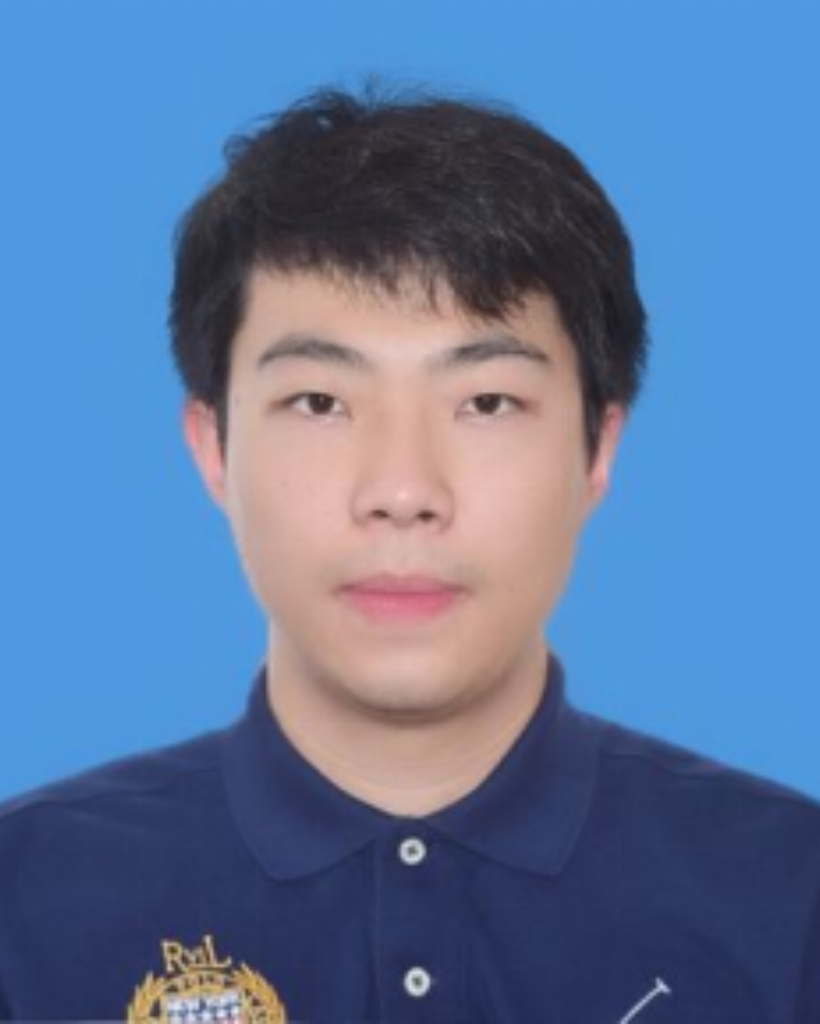}}]{SHUAI WANG}~(Senior Member, IEEE) received the B.Eng. and M.Eng. degrees from Beijing University of Posts and Telecommunications (BUPT), in 2011 and 2014 respectively, and the Ph.D. degree from The University of Hong Kong (HKU) in 2018. He is currently a Professor with Shenzhen Institutes of Advanced Technology (SIAT), Chinese Academy of Sciences, where he leads the Intelligent Networked Vehicle Systems (INVS) Laboratory. His research interests include robot learning and networked intelligence. He serves as an Editor for IEEE Transactions on Mobile Computing and IEEE Open Journal of the Communications Society.
\end{IEEEbiography}

\end{document}